%% file: main.tex
\documentclass[10pt,conference]{IEEEtran}
\IEEEoverridecommandlockouts
\usepackage[T1]{fontenc}
\usepackage{cite}
\usepackage{amsmath,amssymb,amsfonts}
\usepackage{algorithmic}
\usepackage{graphicx}
\usepackage{textcomp}
\usepackage{xcolor}
\usepackage{hyperref}
\hypersetup{hidelinks}
\usepackage{booktabs}
\usepackage{multirow}
\usepackage{balance}
\usepackage{tikz}
\usetikzlibrary{arrows.meta,positioning,shapes.geometric,calc,fit,backgrounds}
\definecolor{oiBlue}{HTML}{0072B2}
\definecolor{oiSky}{HTML}{56B4E9}
\definecolor{oiGreen}{HTML}{009E73}
\definecolor{oiOrange}{HTML}{E69F00}
\definecolor{oiVermillion}{HTML}{D55E00}

\newcommand{\NAME}{\textsc{TreeRA}}
\begin{document}

\title{Beyond Linear Exploration: Tree-Guided Code Retrieval for Automated Program Repair}
\author{%
\IEEEauthorblockN{Jiawen Song, Bingfei Zhang, Sai Gao, Hao Wu, Yinxia Hong, Xueyao Zhang\\
Zhengxin Luo, Junwei Xing, Hui Li, Yunpeng Peng, Zhi Zang}
\IEEEauthorblockA{Baidu Inc.}}
\maketitle

\input{sections/abstract}
\input{sections/intro}
\input{sections/fig_overview}
\input{sections/related}

\input{sections/approach}
\input{sections/eval_setup}
\input{sections/eval_rq1}
\input{sections/eval_rq2}

\input{sections/eval_rq3}
\input{sections/eval_rq4}
\input{sections/discussion}
\input{sections/availability}
\input{sections/conclusion}

\input{sections/bib}

\end{document}

%% file: sections/abstract.tex
\begin{abstract}
Effective code retrieval---identifying the code locations relevant to a given issue---is a prerequisite for automated program repair.
Current LLM agents explore a repository through free, multi-turn tool calls whose observations accumulate in the context as one linear trace; the retrieval state (what has been explored, what remains, which hypotheses are open) is held only implicitly by the LLM.
We observe two recurring failures of such linear exploration: \emph{direction drift}, where the LLM repeatedly explores already-covered regions, and \emph{premature termination}, where retrieval stops before verifying critical hypotheses.

We propose \NAME, a tree-guided retrieval agent that keeps the retrieval state explicit and persistent: a search tree whose frontier and edge lifecycle are controlled by an external scheduler, while the LLM decides what to explore next.
Retrieved code is annotated as evidence with modification priorities and synthesized into a summary whose file and line anchors are resolved against repository content.

On SWE-bench Verified, \NAME\ reaches 76.8\% resolved, 2.8 percentage points over the same repair agent without it, and achieves higher localization precision than Agentless and LocAgent re-run with the same LLM (0.732 vs.\ 0.645 on the same instances).
We further evaluate on SWE-bench Pro, with component ablations, tree-free agentic baselines and alternative scheduling policies, and analyze cost and the two failure modes on the trajectories.
\end{abstract}

\begin{IEEEkeywords}
code retrieval, retrieval tree, code localization, structured exploration, automated program repair
\end{IEEEkeywords}

%% file: sections/intro.tex
\section{Introduction}
\label{sec:intro}

Identifying the code locations relevant to a reported issue---\emph{code localization}---is a prerequisite
for virtually all automated program repair tasks. Recent benchmarks such as SWE-bench
\cite{jimenez2024swebench} and its human-validated subset SWE-bench Verified (500 instances)
\cite{openai2024swebenchverified} have confirmed that localization quality directly determines repair
success \cite{jimenez2024swebench}.

Current localization approaches fall into two groups. General-purpose coding agents such as SWE-agent \cite{yang2024sweagent} and OpenHands
\cite{wang2025openhands} give the LLM free-form access to the repository through tool calls and leave the search strategy to it. Localization-specific methods, which define the state of the art for this stage, add structure to the search: Agentless \cite{xia2024agentless} localizes through a fixed hierarchy of prompts (file, code element, line), LocAgent \cite{chen2025locagent} lets an LLM agent traverse a heterogeneous code graph, and OrcaLoca \cite{yu2025orcaloca} schedules agent actions by priority over a code graph. None of them makes the exploration directions that the LLM opens, and whether each has been resolved, an explicit and persistent state that controls the search.

\textbf{Linear exploration.} We call an agent's retrieval \emph{linear} when it is carried out within one growing context: each tool call and its observation are appended to the same conversation, and the next step is decided by reading this linearly growing trace. Exploration thus continues along a single line of reasoning, and what has been explored and what remains open are held only implicitly in that trace. Linear does not mean single-file or sequential---such an agent may open many files or revisit earlier hypotheses---but every step extends the same accumulated context rather than a retrieval state kept outside the LLM.

We observe two recurring failure modes of linear exploration: \emph{direction drift}, where the agent repeatedly revisits already-covered code
regions, and \emph{premature termination}, where the agent declares retrieval complete before verifying
critical hypotheses.

In this paper we present \NAME, a retrieval agent whose contribution is \emph{explicit, persistent retrieval state under frontier and lifecycle control, with a tree as its data structure}. Nodes represent code contexts and edges represent four
types of exploration decisions (depth tracing, breadth scanning, hypothesis verification, upstream tracing). A frontier scheduler dispatches pending edges each round; edge lifecycle management closes stale and failed directions; retrieved blocks are annotated as evidence and summarized with anchors resolved against repository content.

We evaluate \NAME\ on SWE-bench Verified and SWE-bench Pro against the same repair agent without it and against Agentless and LocAgent, and study its components, scheduling policies and cost (Section~\ref{sec:eval}).

Our main contributions are:
\begin{itemize}\setlength{\itemsep}{1pt}\setlength{\parsep}{0pt}\setlength{\topsep}{2pt}
    \item A tree-guided code retrieval framework that keeps the retrieval state explicit and persistent, replacing linear LLM exploration with a three-phase
          pipeline: tree exploration with frontier scheduling and ordered parallel dispatch, evidence
          annotation with EVIDENCE tagging, and anchored summarization that produces evidence-grounded summaries
          for downstream repair.
    \item Three complementary robustness mechanisms---edge management, protocol compliance enforcement, and graceful degradation---that keep code exploration bounded and reduce the effect of malformed or
          incomplete LLM outputs.
    \item An evaluation on SWE-bench Verified and SWE-bench Pro against the same repair agent without \NAME, with ablations that remove one component at a time, tree-free agentic baselines and alternative scheduling policies under identical round and time limits, and an analysis of cost and of the two failure modes.
\end{itemize}

%% file: sections/fig_overview.tex
\definecolor{oiPurple}{HTML}{CC79A7}
\begin{figure*}[t]
\centering
\resizebox{\textwidth}{!}{%
\begin{tikzpicture}[
    >=Stealth,
    font=\sffamily\scriptsize,
    f6/.style={font=\sffamily\fontsize{6}{7.2}\selectfont},
    sys/.style={draw=black!50, fill=white, rounded corners=2pt, align=center,
                line width=0.5pt, inner sep=2.5pt, f6},
    llm/.style={sys, draw=oiPurple!85!black, fill=oiPurple!10, line width=0.6pt},
    badge/.style={fill=oiPurple!85!black, text=white, rounded corners=1pt,
                  font=\sffamily\bfseries\fontsize{4.6}{5}\selectfont, inner xsep=1.6pt, inner ysep=0.9pt},
    tnode/.style={draw=black!55, fill=white, rounded corners=1.5pt,
                  font=\ttfamily\fontsize{5}{6}\selectfont, inner sep=1.8pt, minimum height=0.34cm},
    keynode/.style={tnode, draw=oiOrange!80!black, fill=oiOrange!22, line width=0.7pt},
    edone/.style={->, line width=0.7pt, draw=oiGreen!65!black},
    epend/.style={->, line width=0.7pt, dashed, draw=oiBlue!70!black},
    eclosed/.style={->, line width=0.7pt, densely dotted, draw=black!45},
    elbl/.style={font=\sffamily\itshape\fontsize{5.6}{6.5}\selectfont, text=black!65, inner sep=0.8pt},
    flow/.style={->, line width=0.9pt, draw=black!60},
    sflow/.style={->, line width=0.7pt, draw=black!60},
    flowlbl/.style={font=\sffamily\fontsize{5.8}{6.8}\selectfont, text=black!60, align=center, inner sep=1pt},
    note/.style={font=\sffamily\itshape\fontsize{5.8}{6.8}\selectfont, text=black!60, align=center},
    sub/.style={font=\sffamily\bfseries\fontsize{6}{7}\selectfont},
    guard/.style={->, line width=0.7pt, dashed, draw=oiBlue!65!black},
    qslot/.style={draw=oiBlue!70!black, fill=oiSky!18, minimum width=0.5cm, minimum height=0.34cm,
                  inner sep=0pt, font=\sffamily\fontsize{6}{7}\selectfont},
    chip/.style={rounded corners=1.5pt, font=\ttfamily\fontsize{5.8}{6.5}\selectfont, inner sep=1.6pt,
                 minimum height=0.29cm, anchor=west},
    pchip/.style={chip, font=\sffamily\bfseries\fontsize{5.4}{6}\selectfont, minimum width=1.0cm},
    rchip/.style={draw=oiBlue!65!black, fill=white, rounded corners=2pt, align=center,
                  line width=0.55pt, inner sep=2.5pt, font=\sffamily\fontsize{5.8}{6.9}\selectfont},
]
\newcommand{\phasepanel}[6]{%
  \fill[#3, rounded corners=5pt] (#1,0) rectangle (#2,4.4);
  \begin{scope}
    \clip[rounded corners=5pt] (#1,0) rectangle (#2,4.4);
    \fill[#4] (#1,3.9) rectangle (#2,4.4);
  \end{scope}
  \draw[#5, line width=0.8pt, rounded corners=5pt] (#1,0) rectangle (#2,4.4);
  \node[anchor=west, font=\sffamily\fontsize{6.5}{8}\selectfont, text=#5] at (#1+0.1,4.15) {#6};
}
\phasepanel{2.3}{9.1}{oiSky!7}{oiSky!28}{oiBlue!65!black}{\textbf{Phase 1}\enspace Tree Exploration}
\phasepanel{9.95}{13.35}{oiOrange!7}{oiOrange!28}{oiOrange!70!black}{\textbf{Phase 2}\enspace Evidence Annotation}
\phasepanel{14.3}{17.7}{oiGreen!7}{oiGreen!24}{oiGreen!50!black}{\textbf{Phase 3}\enspace Summarization}
\node[note, anchor=east, text=oiBlue!70!black] at (9.0,4.15) {until converged($\mathcal{T}$) or budget};
\node[font=\sffamily\fontsize{6.8}{8}\selectfont\bfseries, text=black!70] at (0.9,4.15) {Input};
\node[font=\sffamily\fontsize{6.8}{8}\selectfont\bfseries, text=black!70] at (19.1,4.15) {Output};

\draw[black!55, fill=white, line width=0.6pt] (0.1,2.5) -- (0.1,3.7) -- (1.45,3.7) -- (1.7,3.45) -- (1.7,2.5) -- cycle;
\draw[black!55, line width=0.6pt] (1.45,3.7) -- (1.45,3.45) -- (1.7,3.45);
\node[sub, font=\sffamily\bfseries\fontsize{6.8}{8}\selectfont, text=black!75] at (0.65,3.42) {Issue};
\foreach \y/\l in {3.13/1.2, 2.93/1.3, 2.73/0.85} \draw[black!25, line width=1.3pt] (0.28,\y) -- ++(\l,0);
\draw[black!55, fill=black!6, line width=0.6pt] (0.1,0.9) -- (0.1,2.05) -- (0.62,2.05) -- (0.76,1.9) -- (1.7,1.9) -- (1.7,0.9) -- cycle;
\node[font=\sffamily\bfseries\fontsize{6.8}{8}\selectfont, text=black!75] at (0.9,1.4) {Repository};
\draw[line width=0.9pt, black!60] (1.7,3.1) -| (2.0,2.2);
\draw[line width=0.9pt, black!60] (1.7,1.4) -| (2.0,2.2);
\draw[flow] (2.0,2.2) -- (2.3,2.2);

\draw[oiBlue!45, dashed, line width=0.5pt, rounded corners=3pt, fill=white] (2.35,0.85) rectangle (6.0,3.8);
\node[sub, anchor=west, text=oiBlue!70!black] at (2.4,3.63) {retrieval tree $\mathcal{T}$};
\node[tnode] (n0) at (4.25,3.3) {N0 repo};
\node[tnode] (n1) at (3.03,2.4) {N1 ansi.go};
\node[tnode] (n2) at (4.16,2.4) {N2 tui/};
\node[tnode, align=center] (n3) at (5.3,2.4) {N3\\terminal.go};
\node[keynode] (n4) at (3.03,1.35) {N4 Render};
\draw[edone] (n0) -- (n1) node[midway, elbl, anchor=south east] {E1 downward};
\draw[epend] (n0) -- (n2);
\draw[epend] (n0) -- (n3);
\node[elbl, anchor=north] at (n2.south) {E2 lateral};
\node[elbl, anchor=north] at (n3.south) {E3 verify};
\draw[edone] (n1) -- (n4) node[midway, elbl, anchor=west, yshift=-0.1cm] {E4 upward};

\node[sub, text=oiBlue!70!black] at (7.45,3.63) {frontier $\mathcal{Q}$ (FIFO)};
\node[qslot] (q1) at (6.6,3.28) {E2};
\node[qslot] (q2) at (7.15,3.28) {E3};
\node[qslot, draw=oiBlue!35, fill=white, dashed] at (7.7,3.28) {};
\node[qslot, draw=oiBlue!35, fill=white, dashed] at (8.25,3.28) {};
\draw[epend] (6.0,3.28) -- (q1.west);
\node[sys] (sched) at (7.45,2.52)
    {\textbf{scheduler}\\dispatch up to $K{=}4$ edges\\{\itshape (parallel once $|\mathcal{Q}|\geq 2$)}};
\draw[sflow] (7.45,3.11) -- (sched.north);
\node[llm] (c2) at (6.6,1.45) {\textbf{E2}\\focused ctx};
\node[llm] (c3) at (8.3,1.45) {\textbf{E3}\\focused ctx};
\node[badge] at (c2.north east) {LLM};
\node[badge] at (c3.north east) {LLM};
\node[font=\bfseries, text=oiPurple!85!black] at (7.45,1.45) {$\parallel$};
\draw[sflow] (sched.south) -- (c2.north);
\draw[sflow] (sched.south) -- (c3.north);
\draw[line width=0.7pt, black!60] (c2.south) -- (6.6,0.32);
\draw[line width=0.7pt, black!60] (c3.south) |- (6.6,0.32);
\draw[sflow] (6.6,0.32) -| (4.02,0.85);
\node[flowlbl, anchor=south] at (5.35,0.34) {\texttt{<tree\_updates>}\\report / register / propose};

\draw[flow] (9.1,2.2) -- (9.95,2.2) node[midway, flowlbl, anchor=south, yshift=1pt] {raw\\blocks};
\draw[flow] (13.35,2.2) -- (14.3,2.2) node[midway, flowlbl, anchor=south, yshift=1pt] {evidence};
\draw[flow] (17.7,2.2) -- (18.25,2.2);

\node[sub, text=oiOrange!75!black] at (11.65,3.63) {effective blocks map $\mathcal{B}$};
\foreach \y/\f in {3.25/{ansi.go}, 2.92/{terminal.go}, 2.59/{tui/*.go}} {
  \node[chip, draw=black!45, fill=white, minimum width=2.2cm] at (10.55,\y) {\f};
  \fill[oiBlue!65!black] (10.55,\y-0.145) rectangle (10.62,\y+0.145);
}
\node[note] at (11.65,2.25) {registered node $\Rightarrow$ valid block};
\node[llm] (tag) at (11.65,1.62) {\textbf{EVIDENCE tagging}\\priority UNFOLD-$k$ / FOLD};
\node[badge] at (tag.north east) {LLM};
\draw[sflow] (11.65,2.1) -- (tag.north);
\node[pchip, draw=oiOrange!80!black, fill=oiOrange!30] (u1) at (10.35,0.8) {UNFOLD-1};
\node[chip] at (u1.east) {ansi.go\,:\,Render};
\node[pchip, draw=black!40, fill=black!10] (f1) at (10.35,0.44) {FOLD};
\node[chip] at (f1.east) {tui/*.go};
\draw[sflow] (tag.south) -- (11.65,0.97);

\node[sys] (anc) at (15.9,3.15) {\textbf{file / line anchoring}\\resolved against the repository};
\node[llm] (syn) at (15.9,2.0) {\textbf{budgeted synthesis}\\UNFOLD in full, FOLD as refs};
\node[badge] at (syn.north east) {LLM};
\draw[sflow] (anc.south) -- (syn.north);
\node[note] at (16.0,0.75) {paths and line numbers come from\\the repository, not from the LLM};
\draw[->, line width=0.65pt, densely dashed, draw=oiGreen!55!black] (3.85,4.4) |- (17.6,4.72) -- (17.6,2.0) -- (syn.east);
\node[note, fill=white, inner sep=1.5pt] at (10.9,4.72) {tree narrative: explored, excluded and unverified edges};

\draw[black!55, fill=white, line width=0.6pt] (18.25,1.15) -- (18.25,3.7) -- (19.7,3.7) -- (19.95,3.45) -- (19.95,1.15) -- cycle;
\draw[black!55, line width=0.6pt] (19.7,3.7) -- (19.7,3.45) -- (19.95,3.45);
\node[align=center, font=\sffamily\bfseries\fontsize{6.4}{7.4}\selectfont, text=oiGreen!40!black] at (19.05,3.3) {Evidence\\Summary};
\node[anchor=north west, align=left, font=\ttfamily\fontsize{5.4}{6.6}\selectfont, text=black!75] at (18.3,2.9)
    {\textcolor{oiOrange!80!black}{\textbf{[U1]}} ansi.go\\\ \ Render L$i$--$j$\\\textcolor{black!55}{\textbf{[F]}} tui/*.go\\[2pt]{\sffamily\itshape limitations:}\\{\sffamily\itshape unverified edges}};
\node[sys] (main) at (19.1,0.4) {main agent\\(patch generation)};
\draw[sflow] (19.1,1.15) -- (main.north);

\draw[oiBlue!65!black, dashed, line width=0.7pt, rounded corners=5pt, fill=oiSky!5] (2.3,-0.35) rectangle (17.7,-1.85);
\node[align=center, font=\sffamily\bfseries\itshape\fontsize{6.8}{8}\selectfont, text=oiBlue!70!black] at (3.15,-1.1) {Robustness\\mechanisms};
\node[rchip] (em) at (6.4,-1.1)
    {\textbf{Edge management}\\no-yield edges are closed as failed / retired;\\for an incomplete round output, only the\\missing part is recovered};
\draw[guard] (em.north) -- (6.4,0);
\draw[oiBlue!50, densely dashed, line width=0.5pt, rounded corners=3pt] (9.6,-0.5) rectangle (17.55,-1.7);
\node[rchip] (pce) at (11.6,-1.1)
    {\textbf{Protocol compliance enforcement}\\outputs checked against the protocol;\\a violation retries only the affected\\batch, with capped retries};
\node[rchip] (gd) at (15.6,-1.1)
    {\textbf{Graceful degradation}\\when budgets run out, fall back to\\coarser evidence; failed or unexplored\\directions are reported as limitations};
\draw[guard] (11.65,-0.5) -- (11.65,0);
\draw[guard] (16.0,-0.5) -- (16.0,0);

\begin{scope}[shift={(18.25,-0.45)}]
  \tikzset{lg/.style={font=\sffamily\fontsize{5.8}{6.5}\selectfont, anchor=west, inner sep=1pt}}
  \node[badge] at (0.17,0) {LLM};                    \node[lg] at (0.42,0) {LLM call};
  \node[sys, minimum width=0.3cm, minimum height=0.18cm, inner sep=0pt] at (0.17,-0.25) {}; \node[lg] at (0.42,-0.25) {system step};
  \node[keynode, minimum width=0.3cm, minimum height=0.18cm, inner sep=0pt] at (0.17,-0.5) {}; \node[lg] at (0.42,-0.5) {key node};
  \draw[edone] (0,-0.75) -- (0.34,-0.75);            \node[lg] at (0.42,-0.75) {completed edge};
  \draw[epend] (0,-1.0) -- (0.34,-1.0);              \node[lg] at (0.42,-1.0) {pending edge};
  \draw[eclosed] (0,-1.25) -- (0.34,-1.25);          \node[lg] at (0.42,-1.25) {failed / retired};
\end{scope}
\end{tikzpicture}%
}
\caption{Overview of the tree-guided code retrieval pipeline. The system takes an issue description and
repository as input, explores the codebase via a structured search tree with ordered parallel edge
dispatch (Phase~1), annotates collected code blocks as evidence (Phase~2), and produces an
evidence-anchored summary (Phase~3). Edge management keeps exploration in Phase~1 progressing; protocol compliance enforcement and graceful degradation guard the outputs of Phases~2 and~3 (Section~\ref{sec:robustness}).}
\label{fig:overview}
\end{figure*}
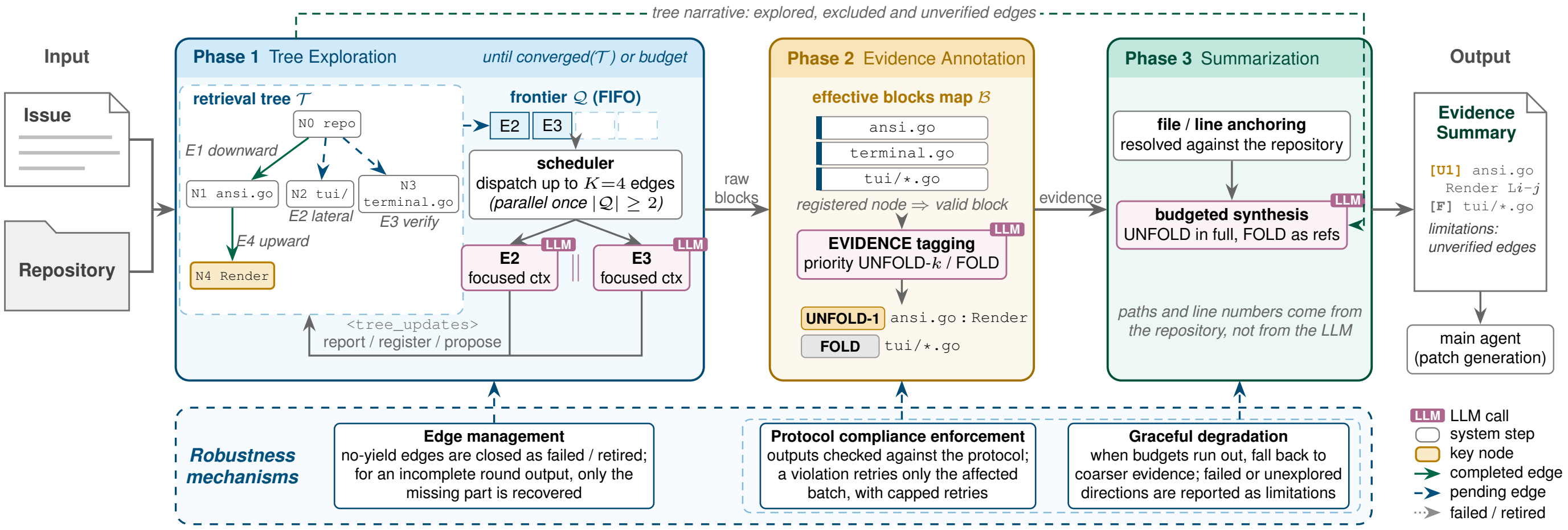

%% file: sections/related.tex
\section{Related Work}
\label{sec:related}

\subsection{LLM-Based Software Engineering Agents}

The advent of LLMs has spurred the development of autonomous agents \cite{yao2023react, shinn2023reflexion} that interact with software
repositories through tool-use interfaces. SWE-agent \cite{yang2024sweagent} introduces an agent-computer
interface that maps repository actions to bash commands, enabling LLMs to navigate and edit code.
OpenHands \cite{wang2025openhands} generalizes this paradigm with the CodeAct agent architecture, which
consolidates file editing, command execution, and web browsing into executable code snippets.
RepairAgent \cite{bouzenia2025repairagent}, the first autonomous LLM-based agent for program repair,
equips the LLM with bug-specific tools for reading code, searching the codebase, and validating patches.
SWE-Search \cite{antoniades2025swesearch} applies Monte Carlo Tree Search (MCTS) to software agents,
enabling backtracking and iterative refinement of solution trajectories. While SWE-Search uses tree search
at the \emph{solution} level (exploring alternative patch trajectories), our approach applies structured
search at the \emph{retrieval} level---organizing code exploration itself as a search tree with
explicit, persistent exploration state.

Recent coding agents also give the LLM more structure for exploration. Claude Code delegates search to a read-only Explore sub-agent with its own context~\cite{claudecode}, and several agents expose task-list tools that the LLM can update while it works. In both cases the LLM decides what is recorded and whether the record is followed, whereas \NAME\ keeps and enforces the exploration state in a controller outside the LLM. Section~\ref{sec:rq2} compares \NAME\ with both.

\subsection{Code Localization for Program Repair}

Code localization has been studied extensively in the fault localization and repair literature \cite{legoues2012genprog}. Spectrum-based
techniques (SBFL) \cite{jones2005empirical} rank suspicious program elements using test execution traces,
while information-retrieval methods \cite{zhou2012should} leverage textual similarity between bug reports
and source code. More recently, LLM-based approaches \cite{xia2023automated} have shifted localization from static analysis to
prompt-driven retrieval. Agentless \cite{xia2024agentless} performs hierarchical localization through a
three-layer prompting pipeline (file $\to$ code elements $\to$ fine-grained lines) without any agent loop.
LocAgent \cite{chen2025locagent} constructs a directed heterogeneous code graph and uses LLM-guided
multi-hop traversal to locate relevant code at file, module, and function granularity.
RepoGraph \cite{ouyang2025repograph} builds a repository-level code graph as a plug-in module that
provides structural navigation for both procedural and agent-based frameworks.
OrcaLoca \cite{yu2025orcaloca} integrates priority scheduling with distance-aware context pruning over
a simplified code graph. These methods structure the search space or the procedure; none keeps the exploration directions the LLM opens, and their resolution, as an explicit state that controls the search, which is what \NAME\ adds.

\subsection{Retrieval-Augmented Code Understanding}

Retrieval-augmented generation (RAG) \cite{lewis2020retrieval} combines parametric LLM knowledge with
non-parametric retrieval to ground model outputs in external evidence. In the software engineering domain, retrieval-augmented approaches have been applied to code
completion \cite{zhang2023repocoder, lu2022reacc}, and
AutoCodeRover \cite{zhang2024autocoderover} combines AST-aware code search with spectrum-based fault
localization to retrieve bug-relevant context iteratively. Code Graph Model (CGM) \cite{tao2025cgm}
integrates repository code graph structures directly into the LLM's attention mechanism, enabling the model
to comprehend functions and files through both semantic information and structural dependencies.
Unlike standard RAG, which retrieves fixed-size passages, code localization requires structured navigation
across files, functions, and call chains. Our approach organizes this retrieval as a search tree with explicit, persistent
exploration state,
rather than flat document retrieval or graph traversal.

%% file: sections/approach.tex
\section{Approach}
\label{sec:approach}

\subsection{Overview}

Given a repository and a natural language issue description, our goal is to identify the code locations
relevant to the issue and produce a structured evidence summary for downstream patch generation.
We design a three-phase retrieval pipeline, where each phase addresses a specific challenge in
LLM-based code localization:

\textbf{Phase~1: Retrieval tree exploration.}
Effective code localization requires both \emph{depth} (tracing call chains to reach root causes) and
\emph{breadth} (scanning related files to avoid missing relevant code). In linear exploration both
are left to the LLM, which may drift between already-covered regions or stop before checking open
hypotheses. We instead keep the retrieval state as an explicit search tree: every exploration direction is a typed edge recorded outside the LLM context, an external scheduler selects pending edges, an edge closes only by an explicit report or a lifecycle rule, and parent--child links between code contexts drive context construction.

\textbf{Phase~2: Evidence annotation.}
Raw retrieved code varies greatly in relevance, and passing all of it to the repair agent wastes context and dilutes attention.
We address this through a two-level annotation process: during retrieval, code blocks are implicitly
classified by whether the LLM registered their files as tree nodes (valid) or not (invalid), forming
an effective blocks map $\mathcal{B}$; after exploration completes, the LLM assigns priorities
(unfold/fold) and produces \emph{EVIDENCE tags} that delineate the most diagnostic code regions
within $\mathcal{B}$, yielding a refined evidence set for summarization.

\textbf{Phase~3: Summarization.}
Even after annotation, the collected evidence may span multiple files and contain redundant or
overlapping information. A flat concatenation of evidence blocks does not provide the main agent with
a coherent understanding of the issue's root cause. Moreover, directly asking the LLM to output code
snippets in the summary introduces hallucination risks---the model may fabricate file paths, shift line
numbers, or invent function names that do not exist in the repository. We address this by synthesizing
annotated evidence into a structured summary that distills key findings, organizing evidence by
relevance and eliminating redundancy. Code in the summary is \emph{anchored} to evidence blocks
collected during Phase~1 and selected during Phase~2, and file paths and line ranges are resolved
against the repository before they are emitted, so that the evidence passed to the main agent is
grounded in repository content.

Figure~\ref{fig:overview} illustrates the overall pipeline. Three robustness mechanisms (Section~\ref{sec:robustness}) reduce the effect of malformed or incomplete LLM outputs: edge management during exploration, and protocol compliance enforcement and graceful degradation on the annotation and summary outputs.

\subsection{Retrieval Tree Exploration}
\label{sec:tree}

The core of our approach is a retrieval tree that restructures linear, round-by-round exploration into
structured search. The tree structure enables \emph{ordered parallel edge dispatch}: multiple pending
edges from the frontier are processed concurrently within a single retrieval round, following tree
dependencies (parent nodes before child nodes), so one retrieval round can cover several related
code regions. Once the frontier holds at least two pending edges, the parallel dispatch mechanism assigns
each edge an independent, focused context rather than overloading a single LLM
request with many edges at once; we observed instruction compliance to drop when many exploration
directions share one context. We first
describe the tree data model, then the frontier scheduling and parallel dispatch mechanism that
drives exploration, and finally how context is constructed for each round.

\textbf{Tree data model.}
We formally define the retrieval tree as a tuple $\mathcal{T} = (\mathcal{N}, \mathcal{E}, \mathcal{Q})$,
where $\mathcal{N}$ is the set of nodes, $\mathcal{E}$ is the set of directed edges, and $\mathcal{Q}$
is the frontier queue of pending edges. Each node $n \in \mathcal{N}$ represents a code context with
attributes: a unique identifier, entity type $\tau_n \in \{\texttt{file}, \texttt{directory},
\texttt{symbol}\}$, repository path $p_n$, registration reason $r_n$, and a boolean flag
$k_n \in \{0, 1\}$ indicating whether the node contains direct evidence relevant to the query
(i.e., its file hosts core implementation logic rather than merely serving as an entry point).
Each edge $e \in \mathcal{E}$ represents an exploration decision from a source node $s_e \in \mathcal{N}$,
with attributes: a unique identifier, edge type $\tau_e$, exploration description $d_e$, trigger reason,
and status $\sigma_e \in \{\texttt{pending}, \texttt{active}, \texttt{completed}, \texttt{failed}, \texttt{retired}\}$.
The set of all edges from node $n$ is denoted $\mathcal{E}(n) = \{e \in \mathcal{E} \mid s_e = n\}$.
Key nodes ($k_n = 1$) are prioritized in the annotation and summarization phases
(Section~\ref{sec:evidence}); their code is given the highest priority in the final evidence set.
A node is \emph{sufficient} when all its outgoing edges are closed and no further exploration
is needed:
\begin{equation}
\label{eq:sufficient}
\text{sufficient}(n) \iff \forall e \in \mathcal{E}(n): \sigma_e \notin \{\texttt{pending}, \texttt{active}\}
\end{equation}

We define three levels of convergence that determine when exploration terminates:

\textbf{Edge convergence.}
An edge $e$ converges when it has been explored and reported with productivity metadata by the LLM,
or when the system closes it by a lifecycle rule (Table~\ref{tab:params}): an edge that yields no new evidence over a fixed number of dispatch cycles becomes \texttt{failed}, and a pending edge without new evidence for a fixed number of rounds becomes \texttt{retired}; before either rule closes an edge whose tool results contain readable code, the edge is given one more cycle:
\begin{equation}
\label{eq:edge_conv}
\text{converged}(e) \iff \sigma_e \in \Sigma_{\text{closed}}
\end{equation}
where $\Sigma_{\text{closed}} = \{\texttt{completed}, \texttt{failed}, \texttt{retired}\}$.

\textbf{Node convergence.}
A node $n$ converges when all its declared outgoing edges have converged \emph{and}
every required edge category is either covered or explicitly waived by the LLM:
\begin{align}
\label{eq:node_conv}
\text{converged}(n) \iff &\bigl(\forall e \in \mathcal{E}(n): \text{converged}(e)\bigr) \notag\\
\land\;& \forall \tau \in \mathcal{C}: \bigl(\text{covered}(n, \tau) \lor \text{waived}(n, \tau)\bigr)
\end{align}
where $\mathcal{C} = \{\texttt{trace}, \texttt{lateral}, \texttt{verify}\}$ is the set
of required edge categories (\texttt{trace} covers the downward and upward edge types defined below), $\text{covered}(n, \tau)$ means at least one edge of category $\tau$ from $n$ has
converged, and $\text{waived}(n, \tau)$ means the LLM has declared that category unnecessary for $n$ via
\texttt{node\_category\_waiver} (e.g., a leaf symbol node waiving the \texttt{trace} category because
it has no callees or callers). The first conjunct ensures that all already-declared edges are explored before the node
can exit the frontier; the second conjunct prevents the node from being considered sufficient while
required exploration directions remain unaddressed.

\textbf{Tree convergence.}
The entire retrieval tree converges when the frontier is empty and all key nodes have converged:
\begin{equation}
\label{eq:tree_conv}
\text{converged}(\mathcal{T}) \iff \mathcal{Q} = \emptyset \land
\forall n \in \mathcal{N}_{key}: \text{converged}(n)
\end{equation}
where $\mathcal{N}_{key} = \{n \in \mathcal{N} \mid k_n = 1\}$ denotes the set of evidence-bearing
key nodes. Tree convergence triggers the transition from Phase~1 (exploration)
to Phases~2 and~3 (annotation and summarization). This hierarchy guarantees that every direction
the LLM has instantiated is reported, failed or retired before summarization; it does not guarantee that
every relevant region of the repository has been instantiated (Section~\ref{sec:discussion}).
Exploration also stops at the round or time budget; the summary then lists the edges left unexplored.

We define four edge types for code exploration, grouped into the three categories of $\mathcal{C}$ above:
\begin{itemize}
    \item \textbf{Downward} (\texttt{trace} category): Tracing along call chains or containment hierarchies
          (e.g., ``trace the ANSI processing function call chain in \texttt{ansi.go}'').
    \item \textbf{Lateral} (\texttt{lateral} category): Scanning sibling files or related components
          (e.g., ``explore other rendering files in the \texttt{tui/} directory'').
    \item \textbf{Verify} (\texttt{verify} category): Hypothesis verification to confirm or rule out specific code locations
          (e.g., ``confirm whether the project defines its terminal backend in \texttt{terminal.go}'').
    \item \textbf{Upward} (\texttt{trace} category): Upstream tracing to callers or definition origins
          (e.g., ``trace callers of the \texttt{Render} function'').
\end{itemize}

At each round, the LLM outputs exploration results in a structured XML format (\texttt{<tree\_updates>})
that reports completed edges with productivity metadata, registers new nodes discovered during
exploration, and proposes new edges for subsequent rounds (Figure~\ref{fig:tree} shows an example
state). This unified format co-locates
exploration results and planning in a single structured output, reducing the LLM's cognitive
burden compared to requiring separate responses for different exploration actions.

\input{sections/fig_tree}

\textbf{Frontier scheduling.}
Rather than allowing the LLM to freely choose exploration directions, we maintain a queue of pending
edges (the \emph{frontier}) $\mathcal{Q} = \{e \in \mathcal{E} \mid \sigma_e = \texttt{pending}\}$ and
select tasks from this queue for each round. At the start of each round $t$, the system selects a subset
$\mathcal{Q}_t \subseteq \mathcal{Q}$ of pending edges as explicit tasks and injects them into the
LLM's context. The LLM explores these edges using repository tools (\texttt{read\_file},
\texttt{grep\_content}, \texttt{codebase\_search}) and reports results via \texttt{<tree\_updates>}.
After parsing the output, the system updates edge statuses, adds newly proposed edges to $\mathcal{Q}$,
and computes $\mathcal{Q}_{t+1}$. Exploration continues until the tree converges
(Eq.~\ref{eq:tree_conv}) or the round budget is exhausted, so before summarization begins, every
instantiated edge has been reported, failed, or retired, or, if the budget ran out, is listed as
unexplored in the summary.

This queue-driven approach targets \emph{direction drift}---the common failure where the LLM
repeatedly revisits already-covered regions. By explicitly assigning unexplored edges as tasks, the
system keeps directions the LLM has proposed from being dropped because it later chose to investigate
something else; Section~\ref{sec:drift} measures drift directly.

\textbf{Parallel edge dispatch.}
The frontier is kept in FIFO order. Exploration starts in serial mode, where a single LLM context works through the initial edges. Once the frontier holds at least two pending edges, the system switches to parallel mode and dispatches the pending frontier in FIFO order, up to a per-round cap of $K$ edges (default $K\,{=}\,4$): each dispatched edge is processed as an independent sub-call with its own focused, lightweight context (described below), and all sub-calls execute in parallel. The cap bounds the work done per round; because the mean frontier breadth stays below $K$ it rarely binds, so a round usually dispatches the whole frontier and exploration proceeds level by level: edges discovered in round $t$ are dispatched in round $t+1$, so a child edge is only dispatched after its parent has been examined. This parallelism reduces the number of rounds, covering in one round what would require multiple serial rounds.

The tree supplies what this dispatch needs: a frontier of typed edges with parent--child
dependencies that fix the order. Whether ordered dispatch and the tree pay off is tested in
Section~\ref{sec:rq2} (C3, C2 and FlatFrontier, and against an Explore sub-agent baseline); their
cost is reported in Section~\ref{sec:rq4}.

\textbf{Context construction.}
The system employs two context construction strategies depending on the exploration phase.

\emph{Serial mode} (early exploration, before the frontier holds two pending edges):
The system reconstructs a full context prompt from persistent retrieval state rather than
accumulating a long conversational history. As shown in Figure~\ref{fig:context}, the prompt contains
four targeted parts: (1)~\emph{Tree state}: the current tree structure including all nodes, edge statuses,
and the frontier queue, providing full visibility into exploration progress; (2)~\emph{Related-node
blocks}: when the LLM registers a new node, it declares which existing nodes are semantically related
(e.g., via call chains, imports, or type references), forming a \emph{code dependency graph} that
determines which code blocks to inject alongside the current frontier; for nodes without explicit
declarations, file co-location and directory proximity serve as fallback heuristics;
(3)~\emph{Ancestor path code}: source code from nodes along the current node's parent chain in the
tree, providing the retrieval motivation for why the current exploration direction was spawned;
(4)~\emph{Recent read blocks}: code blocks read in the previous and current rounds within a sliding
window, giving the LLM short-term memory of recent tool outputs. This rich context enables the LLM
to plan the initial exploration strategy with global visibility into the tree state and discovered
code dependencies.

\emph{Parallel mode} (at least two pending edges):
Once the frontier holds at least two pending edges, the system switches to parallel mode where
each edge receives a \emph{focused}, lightweight context containing only: the edge's metadata
(node path, edge type, exploration description), the original retrieval intent, and the edge's own
tool history (up to five recent successful tool-call results with truncated output). Global tree
state, cross-edge code blocks, and ancestor paths are intentionally omitted---this keeps the LLM
concentrated on converging its assigned edge rather than processing the growing global context,
which we observed to degrade instruction compliance at large exploration depth. Cross-round
continuity within each edge is maintained through the per-edge tool history; cross-edge continuity
is preserved via \emph{prefetch distribution}, where a parent edge's successful tool results are
propagated to newly registered child edges, allowing them to inherit relevant code context without
re-reading.

In both modes, the annotation phase (Section~\ref{sec:evidence}) assigns
importance priorities to blocks in $\mathcal{B}$; the summarization phase then injects evidence
according to a context budget---if the budget suffices, all valid blocks are included in full,
otherwise only the highest-priority evidence is retained---preventing excessive context from
consuming too much of the main agent's window or diluting its attention over sparse evidence.

\input{sections/fig_context}

\textbf{Why FIFO.} When a node proves relevant, its directly related neighbours are explored before second-order ones, so deeper exploration starts from their evidence. In the parallel phase the frontier is dispatched in FIFO order up to the per-round cap $K$ (default $K\,{=}\,4$), which bounds the work per round; because the mean frontier breadth stays below $K$, the cap rarely binds and same-level siblings are usually dispatched together, so the order seldom changes what runs in a round. Same-round siblings cannot use each other's evidence; they see each other's blocks in the next round through the shared block registry and are reconnected during annotation and summary. Section~\ref{sec:sched} compares this order with depth-first, relevance-ordered and LLM-selected scheduling.

\subsection{Evidence Annotation and Summarization}
\label{sec:evidence}

During retrieval tree exploration, code blocks collected through tool calls are not treated uniformly.
Instead, we employ a two-level process---\emph{node registration} during retrieval implicitly identifies
relevant code, and \emph{evidence tagging} during annotation precisely delineates diagnostic code
regions and assigns modification priorities---as illustrated in Figure~\ref{fig:annotation}.

\input{sections/fig_annotation}

\textbf{Level 1: Block classification (retrieval phase).}
As the LLM explores the repository across multiple rounds, it reads code regions via tool calls
and registers the corresponding files as nodes in the retrieval tree. This registration itself
serves as an implicit relevance judgment: any code block associated with a registered node is
considered \emph{valid}, while code never accessed during exploration is implicitly \emph{invalid}.
The system maintains an \emph{effective blocks map} $\mathcal{B}$ that aggregates these valid blocks,
avoiding the need for the LLM to produce explicit valid/invalid annotations---a design that
reduces per-round output complexity and lets the LLM focus on exploration rather than classification.
Retrieval-round context injection is determined by the tree structure: code blocks from
frontier nodes and their semantically related neighbors (as declared by the LLM during node
registration, with co-location fallback), ancestor path code along the tree's parent chain, and
recently read blocks within a sliding window.
The primary role of $\mathcal{B}$ is to serve as the curated evidence pool for the
annotation and summarization phases that follow.

\textbf{Level 2: Evidence tagging (annotation phase).}
Once the retrieval tree exploration completes, the system reads all valid blocks from $\mathcal{B}$ and
presents their full source code to the LLM in annotation rounds. The LLM identifies which blocks
contain core evidence requiring modification and which provide supporting context, producing
EVIDENCE tags that precisely delineate the most relevant code regions:
\begin{quote}
\footnotesize
\verb|<<<EVIDENCE file="src/ansi.go"|\\
\verb|    scope="Render">>>|\\
\verb|  ... exact code lines from the file ...|\\
\verb|<<<END_EVIDENCE>>>|
\end{quote}
Each EVIDENCE tag carries a priority annotation (\texttt{UNFOLD-1} through \texttt{UNFOLD-4} for
core evidence that requires full code inclusion, or \texttt{FOLD} for supporting evidence
that can be summarized). This is where the unfold/fold distinction is introduced---the LLM, now
focused solely on evidence quality rather than exploration, can make fine-grained priority decisions.
A token budget mechanism enforces that only the highest-priority evidence
is shown in full, while lower-priority evidence is compressed---preventing excessive context from
consuming too much of the main agent's window or diluting its attention over sparse evidence.

A key motivation for this two-level design is \emph{line-number hallucination}: when an LLM is
asked to summarize retrieved code and reference specific locations, it can generate plausible
but non-existent file paths and line numbers, or attributes code to incorrect locations. This is
particularly damaging for automated program repair, because the downstream patch generation phase
relies on accurate location references to apply edits. The annotation phase is designed to leverage
the LLM's strength in understanding and selecting relevant code regions while avoiding its
weakness in freely generating precise line numbers and content. Rather than asking the LLM
to directly output file paths and line ranges---which invites hallucination---the EVIDENCE tagging
mechanism asks the LLM only to select and scope evidence from code it has already read,
with the tag content populated from verified retrieval results rather than freely generated text.

\textbf{Anchoring.}
Because the annotation phase presents code directly from $\mathcal{B}$ in a planned order, the
LLM does not need to recall or generate file paths---it simply marks evidence boundaries on code
it has already been shown. After the annotation is complete, the \emph{anchoring} step
(\texttt{anchorEvidence}) cross-references each EVIDENCE block against the actual repository files
to resolve precise line numbers, since the LLM's scope boundaries may be approximate.
Anchored evidence is included in the final output (Section~\ref{sec:discussion}).

\textbf{Final summary.}
The summarization prompt also carries a narrative generated from the retrieval tree: the key nodes with their explored edges and whether each yielded evidence, the excluded directions, and the trigger of each edge; nodes that were force-converged without exploration are listed as unverified, and the summary must report them as a limitation.
All anchored evidence blocks are organized by priority and injected according to the context budget:
\texttt{UNFOLD} blocks are presented with full source code, while \texttt{FOLD} blocks are compressed
into brief references; if the budget suffices, all evidence is included in full.
This evidence-anchored summary is injected into the main agent's context as the retrieval result,
providing the patch generation phase with the selected code context, with file paths and line
numbers taken from the repository rather than generated by the LLM.

\subsection{Robustness Mechanisms}
\label{sec:robustness}

The retrieval agent runs with the LLM in the loop, and three kinds of failure recur: a round returns an incomplete output or a direction stops making progress; an annotation or summary output violates its protocol; and a usable result is still missing after recovery. Each could be repaired by retrying until it succeeds, but retries add calls and latency to a component whose cost is already substantial. Every mechanism therefore has a bounded budget that trades retrieval effectiveness against efficiency: recovery is local and cheap first, and once the budget is spent the system keeps what it has and marks what is uncertain. The budgets are listed in Table~\ref{tab:params}, and each mechanism is ablated as a single switch in Section~\ref{sec:rq2} (C6--C8).

\textbf{Edge management.} Every exploration edge has an explicit lifecycle. An edge that keeps yielding no evidence is closed as failed or retired instead of consuming further rounds. An incomplete round output is repaired by recovering only its missing part rather than re-running the round. Because retrieval in the parallel phase ends only when every edge has been closed or the round budget runs out, the LLM cannot terminate it prematurely.

\textbf{Protocol compliance enforcement.} Annotation and summary outputs are checked against their structured protocol, and a violation is retried for the affected batch only. Retries are capped, with a larger budget for long blocks, whose annotation saves more downstream context; core evidence that still lacks a fix hint is marked uncertain rather than retried further. Checks whose cost outweighs their benefit, such as re-annotating files flagged by the summary's self-check, are not performed.

\textbf{Graceful degradation.} When these budgets are exhausted, the cheapest available step keeps the result usable: registered nodes that were never read in full are read before annotation, a failed annotation or summary falls back to coarser evidence instead of an empty result, and failed or unexplored directions are reported in the summary as limitations.

%% file: sections/fig_tree.tex
\begin{figure}[t]
\centering
\begin{tikzpicture}[
    >=Stealth, font=\tiny,
    eb/.style={rounded corners=1.5pt, inner sep=1.5pt, minimum height=0.36cm, anchor=west, line width=0.5pt},
    done/.style={eb, draw=oiGreen!60!black, fill=oiGreen!12},
    pend/.style={eb, draw=oiBlue!75!black, fill=oiSky!12, dashed},
    chip/.style={draw=black!60, fill=white, rounded corners=1.5pt, inner sep=1.5pt,
                 minimum height=0.36cm, anchor=west, line width=0.5pt},
    tchip/.style={chip, dashed, draw=oiBlue!75!black},
    link/.style={line width=0.6pt, draw=black!45},
    go/.style={->, line width=0.6pt, draw=oiGreen!60!black},
    gp/.style={->, line width=0.6pt, draw=oiBlue!75!black, dashed},
    ttl/.style={font=\scriptsize\bfseries, text=black!75, anchor=west},
    slot/.style={draw=oiBlue!75!black, fill=oiSky!12, minimum width=1.0cm,
                 minimum height=0.62cm, inner sep=0pt, align=center},
]
\def\ck{\textcolor{oiGreen!55!black}{\checkmark}}
\node[ttl] at (-0.1,0.55) {Retrieval tree state};
\node[chip, fill=black!6] (n0) at (0,0) {\textbf{N0} repo};

\node[done] (e1) at (0.45,-0.62) {\ck\ E1 downward};
\node[chip, right=0.32cm of e1] (n1) {\textbf{N1} \texttt{ansi.go}};
\node[done] (e4) at ([xshift=0.45cm]n1.west |- 0,-1.24) {\ck\ E4 upward};
\node[chip, right=0.32cm of e4] (n4) {\textbf{N4} \texttt{Render}};
\node[pend] (e2) at (0.45,-1.86) {E2 lateral};
\node[tchip, right=0.32cm of e2] (n2) {\textbf{N2} \texttt{tui/}};
\node[pend] (e3) at (0.45,-2.48) {E3 verify};
\node[tchip, right=0.32cm of e3] (n3) {\textbf{N3} \texttt{terminal.go}};

\draw[link] ([xshift=0.2cm]n0.south west) |- (e1.west);
\draw[link] ([xshift=0.2cm]n0.south west) |- (e2.west);
\draw[link] ([xshift=0.2cm]n0.south west) |- (e3.west);
\draw[link] ([xshift=0.2cm]n1.south west) |- (e4.west);
\draw[go] (e1) -- (n1);  \draw[go] (e4) -- (n4);
\draw[gp] (e2) -- (n2);  \draw[gp] (e3) -- (n3);

\node[draw=oiGreen!60!black, fill=oiGreen!7, rounded corners=1.5pt, inner sep=2pt,
      anchor=north west] (meta) at (0,-2.95)
    {\textbf{completed edges store:} \texttt{productive}\,$\cdot$\,\texttt{added}\,$\cdot$\,\texttt{observation}};

\node[slot] (q1) at (6.0,-1.86) {\textbf{E2} lateral};
\node[slot, below=0pt of q1] (q2) {\textbf{E3} verify};
\node[slot, below=0pt of q2, dashed, draw=black!35, fill=white, text=black!45, minimum height=0.32cm] (q3) {$\cdots$};
\node[font=\scriptsize\bfseries, text=black!75, above=1pt of q1] (qt) {Frontier $\mathcal{Q}$};
\node[text=black!55, below=1pt of q3] {FIFO};
\draw[gp] (n2.east) -- (n2.east -| q1.west);
\draw[gp] (n3.east) -- (n3.east -| q2.west);
\coordinate (qe) at ($(q1.south east)!0.5!(q2.north east)$);

\node[draw=black!55, fill=black!3, rounded corners=2pt, align=left, inner sep=3pt,
      anchor=north east] (ctx) at (8.5,0.7)
    {{\scriptsize\bfseries Current round tasks}\\
     {\color{black!55}injected into the LLM context}\\[2pt]
     \textbf{T1}\ E2 lateral: explore \texttt{tui/}\\
     \textbf{T2}\ E3 verify: check \texttt{terminal.go}};
\draw[->, line width=0.8pt, draw=oiBlue!75!black] (qe) -| node[pos=0.75, right] {select $\mathcal{Q}_t$} ([xshift=0.55cm]ctx.south);

\node[anchor=west, text=black!70] at (1.45,0)
    {\tikz[baseline=-0.6ex]\draw[go] (0,0)--(0.35,0); completed\quad
     \tikz[baseline=-0.6ex]\draw[gp] (0,0)--(0.35,0); pending};
\end{tikzpicture}
\caption{Example retrieval tree state during exploration. Completed edges (\checkmark) store productivity
metadata, while pending edges (dashed blue) are placed in the frontier queue and injected as explicit
tasks for the next LLM round.}
\label{fig:tree}
\end{figure}
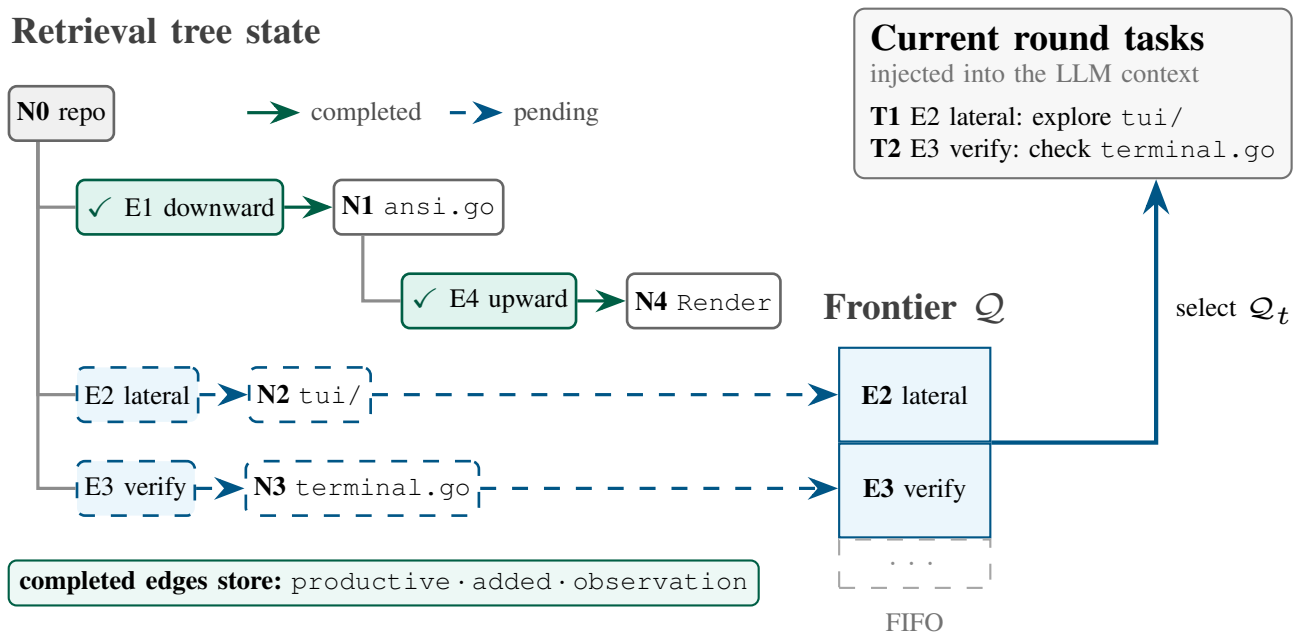

%% file: sections/fig_context.tex
\definecolor{oiPurple}{HTML}{CC79A7}
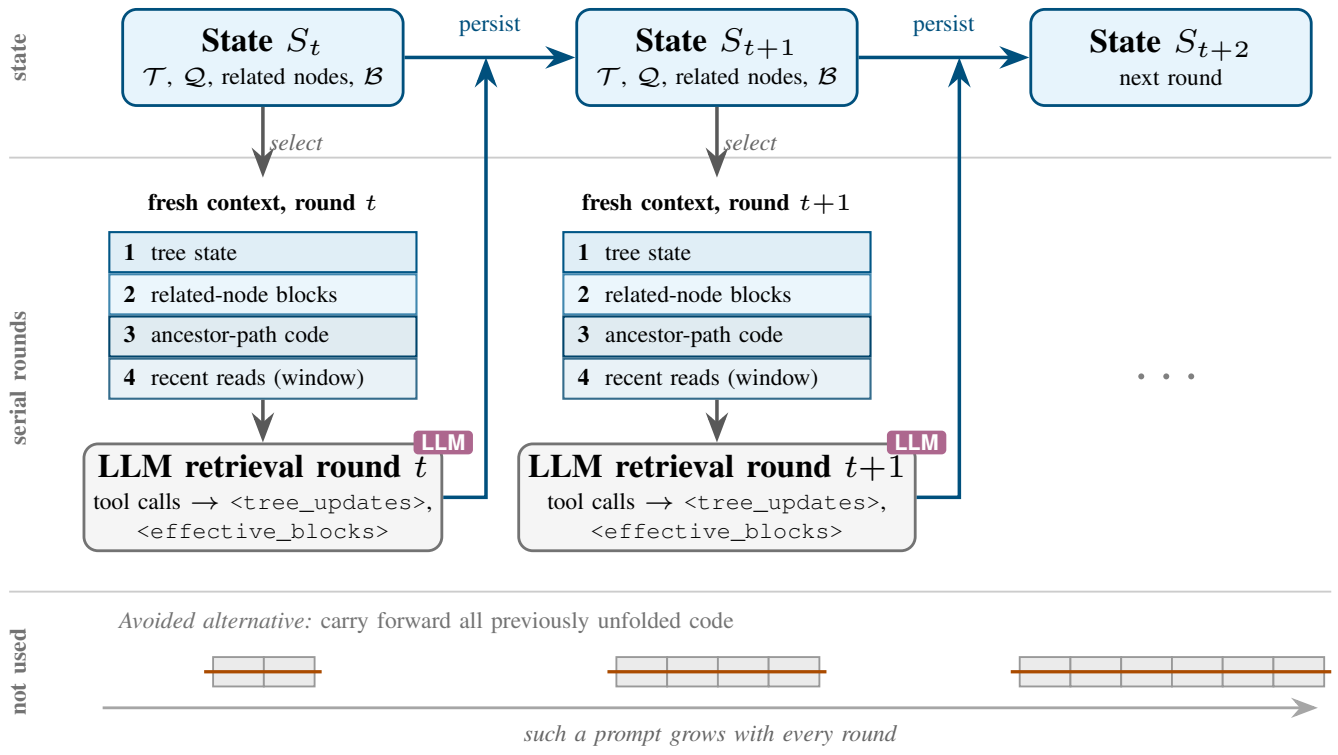
\begin{figure}[t]
\centering
\resizebox{\columnwidth}{!}{%
\begin{tikzpicture}[
    >=Stealth,
    font=\scriptsize,
    snap/.style={draw=oiBlue!70!black, fill=oiSky!14, rounded corners=3pt, line width=0.6pt,
                 align=center, minimum width=2.1cm, minimum height=0.72cm, inner sep=2pt},
    band/.style={draw=#1!75!black, fill=#1!12, line width=0.45pt, font=\tiny,
                 minimum width=2.3cm, minimum height=0.3cm, inner sep=1pt, anchor=north,
                 align=left, text width=2.2cm},
    llm/.style={draw=black!55, fill=black!4, rounded corners=3pt, line width=0.6pt,
                align=center, minimum width=2.5cm, minimum height=0.8cm, inner sep=2pt},
    lane/.style={font=\tiny\bfseries, text=black!55, rotate=90, anchor=south},
    sub/.style={font=\tiny\itshape, text=black!60},
    arr/.style={->, line width=0.75pt, draw=black!65},
    upd/.style={->, line width=0.75pt, draw=oiBlue!70!black},
    hist/.style={draw=black!40, fill=black!8, minimum height=0.22cm, inner sep=0pt},
    llmb/.style={fill=oiPurple!85!black, text=white, rounded corners=1pt,
                 font=\sffamily\bfseries\fontsize{4.6}{5}\selectfont, inner xsep=1.6pt, inner ysep=0.9pt},
]
    \foreach \y in {3.0, -0.25} \draw[black!20, line width=0.4pt] (-0.35,\y) -- (9.55,\y);
    \node[lane] at (-0.1, 3.75) {state};
    \node[lane] at (-0.1, 1.35) {serial rounds};
    \node[lane] at (-0.1, -0.85) {not used};

    \node[snap] (S1) at (1.55, 3.75) {\textbf{State $S_t$}\\[-1pt]{\tiny $\mathcal{T}$, $\mathcal{Q}$, related nodes, $\mathcal{B}$}};
    \node[snap] (S2) at (4.95, 3.75) {\textbf{State $S_{t+1}$}\\[-1pt]{\tiny $\mathcal{T}$, $\mathcal{Q}$, related nodes, $\mathcal{B}$}};
    \node[snap] (S3) at (8.35, 3.75) {\textbf{State $S_{t+2}$}\\[-1pt]{\tiny next round}};
    \draw[upd] (S1) -- (S2) coordinate[midway] (m1);
    \draw[upd] (S2) -- (S3) coordinate[midway] (m2);
    \node[font=\tiny, text=oiBlue!70!black, above=1pt of m1] {persist};
    \node[font=\tiny, text=oiBlue!70!black, above=1pt of m2] {persist};

    \foreach \S/\x/\r/\m/\c in {S1/1.55/t/m1/a, S2/4.95/t{+}1/m2/b} {
        \node[font=\tiny\bfseries, anchor=south] (ct\c) at (\x, 2.45) {fresh context, round $\r$};
        \node[band=oiBlue]          (b1\c) at (\x, 2.45) {\ \textbf{1}\ \ tree state};
        \node[band=oiSky]           (b2\c) at (b1\c.south) {\ \textbf{2}\ \ related-node blocks};
        \node[band=oiBlue!80!black] (b3\c) at (b2\c.south) {\ \textbf{3}\ \ ancestor-path code};
        \node[band=oiSky!80!black]  (b4\c) at (b3\c.south) {\ \textbf{4}\ \ recent reads (window)};
        \draw[arr] (\S.south) -- (ct\c.north) node[midway, right, sub, inner sep=1pt] {select};

        \node[llm, below=0.32cm of b4\c] (L\c) {\textbf{LLM retrieval round $\r$}\\[-1pt]
            {\tiny tool calls $\rightarrow$ \texttt{<tree\_updates>},}\\[-2pt]{\tiny\texttt{<effective\_blocks>}}};
        \node[llmb] at (L\c.north east) {LLM};
        \draw[arr] (b4\c.south) -- (L\c.north);

        \draw[upd] (L\c.east) -- ++(0.32,0) coordinate (k\c) -- (k\c |- \m) ;
    }
    \node[font=\large, text=black!50] at (8.35, 1.35) {$\cdots$};

    \node[font=\tiny, text=black!55, anchor=west] at (0.35, -0.48) {\textit{Avoided alternative:} carry forward all previously unfolded code};
    \foreach \x/\n in {1.55/2, 4.95/4, 8.35/6} {
        \pgfmathsetmacro{\w}{0.38*\n}
        \foreach \i in {1,...,\n}
            \node[hist, minimum width=0.38cm, anchor=west] at ({\x-\w/2+0.38*(\i-1)}, -0.85) {};
        \draw[oiVermillion!80!black, line width=0.7pt] ({\x-\w/2-0.06}, -0.85) -- ({\x+\w/2+0.06}, -0.85);
    }
    \draw[->, black!35, line width=0.6pt] (0.35,-1.12) -- (9.45,-1.12) node[pos=0.5, below, sub] {such a prompt grows with every round};
\end{tikzpicture}%
}
\caption{Stateless round-context reconstruction. In serial mode, each retrieval round rebuilds its prompt from persistent
retrieval state, selecting only tree state, related-node blocks, ancestor-path code, and recent reads
instead of carrying forward all previously unfolded code.}
\label{fig:context}
\end{figure}

%% file: sections/fig_annotation.tex
\definecolor{oiPurple}{HTML}{CC79A7}
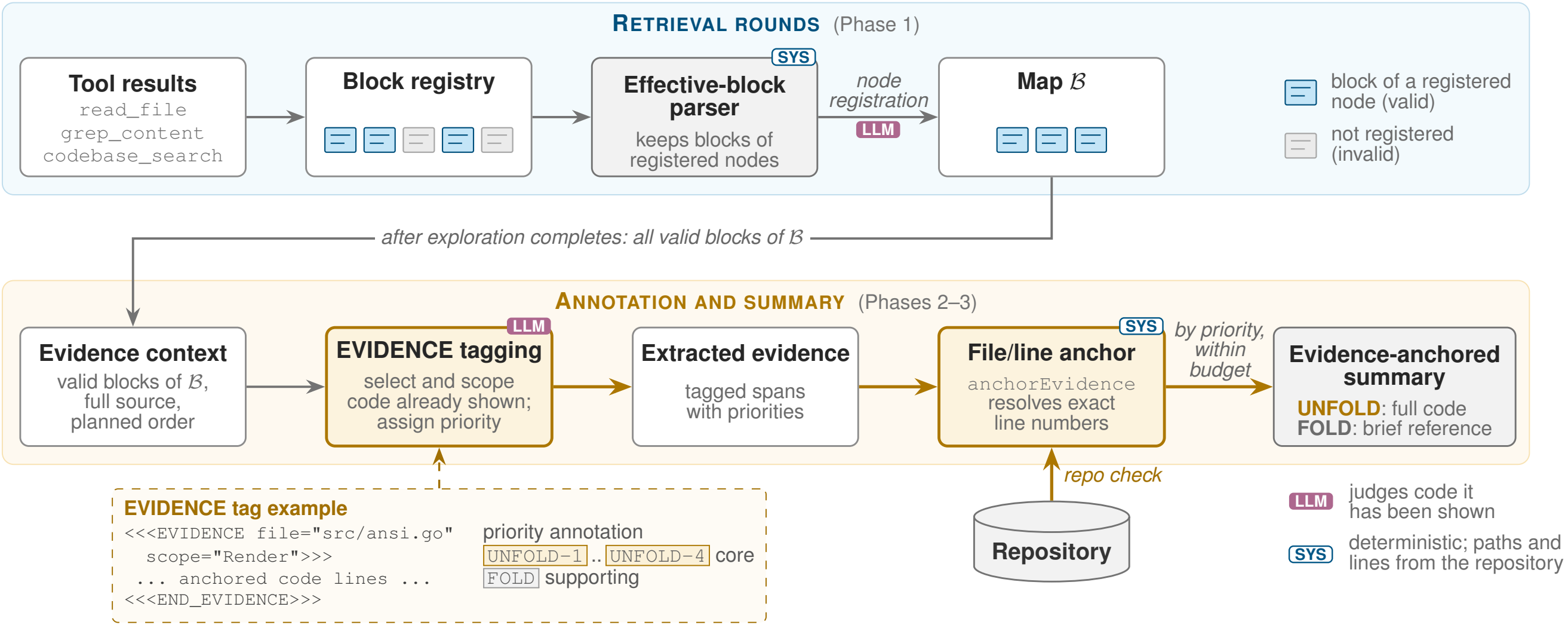
\begin{figure*}[t]
\centering
\resizebox{0.96\textwidth}{!}{%
\begin{tikzpicture}[
    >=Stealth,
    font=\sffamily,
    base/.style={rounded corners=3pt, align=center, font=\footnotesize\sffamily,
                 text width=2.55cm, minimum height=1.45cm, inner sep=3pt, line width=0.6pt},
    data/.style={base, draw=black!45, fill=white},
    proc/.style={base, draw=black!55, fill=black!5},
    key/.style={base, draw=oiOrange!75!black, line width=1.0pt, fill=oiOrange!13},
    sub/.style={font=\scriptsize\sffamily, text=black!58, align=center},
    ttl/.style={font=\footnotesize\sffamily\bfseries, text=black!85},
    llmb/.style={font=\fontsize{5.5}{6}\selectfont\sffamily\bfseries, text=white, fill=oiPurple!85!black,
                 rounded corners=1.5pt, inner xsep=2pt, inner ysep=1pt},
    sysb/.style={font=\fontsize{5.5}{6}\selectfont\sffamily\bfseries, text=oiBlue!75!black, fill=white,
                 draw=oiBlue!75!black, line width=0.5pt, rounded corners=1.5pt,
                 inner xsep=2pt, inner ysep=0.8pt},
    arr/.style={->, line width=0.8pt, draw=black!55},
    keyarr/.style={->, line width=1.1pt, draw=oiOrange!75!black},
    dashedge/.style={->, line width=0.7pt, dashed, draw=oiOrange!70!black},
    lbl/.style={font=\scriptsize\sffamily\itshape, text=black!60, inner sep=1.5pt},
    lanetitle/.style={font=\footnotesize\sffamily\bfseries, anchor=north west, inner sep=0pt},
    chip/.style={font=\tiny\ttfamily, rounded corners=1.5pt, inner xsep=2pt, inner ysep=1.2pt,
                 line width=0.5pt},
    pics/blk/.style 2 args={code={
        \filldraw[draw=#1, fill=#2, line width=0.45pt, rounded corners=0.6pt]
            (-0.19,-0.15) rectangle (0.19,0.15);
        \draw[#1, line width=0.45pt] (-0.12,0.06) -- (0.12,0.06);
        \draw[#1, line width=0.45pt] (-0.12,-0.04) -- (0.05,-0.04);
    }},
]
    \node[data] (tools) at (0,0) {};
    \node[ttl] at ([yshift=-0.32cm]tools.north) {Tool results};
    \node[sub, font=\scriptsize\ttfamily] at ([yshift=-0.2cm]tools.center)
        {read\_file\\grep\_content\\codebase\_search};

    \node[data] (reg) at (3.5,0) {};
    \node[ttl] at ([yshift=-0.32cm]reg.north) {Block registry};
    \foreach \i/\v in {0/1,1/1,2/0,3/1,4/0} {
        \ifnum\v=1
            \pic at ($(reg.center)+(-0.96+0.48*\i,-0.28)$) {blk={oiBlue!70!black}{oiSky!35}};
        \else
            \pic at ($(reg.center)+(-0.96+0.48*\i,-0.28)$) {blk={black!35}{black!8}};
        \fi
    }

    \node[proc] (parser) at (7.0,0) {};
    \node[ttl, align=center] at ([yshift=-0.5cm]parser.north) {Effective-block\\[-1pt]parser};
    \node[sub] at ([yshift=-0.42cm]parser.center) {keeps blocks of\\[-1pt]registered nodes};
    \node[sysb, anchor=center] at ([xshift=-0.3cm]parser.north east) {SYS};

    \node[data] (map) at (11.25,0) {};
    \node[ttl] at ([yshift=-0.32cm]map.north) {Map $\mathcal{B}$};
    \foreach \i in {0,1,2} {
        \pic at ($(map.center)+(-0.48+0.48*\i,-0.28)$) {blk={oiBlue!70!black}{oiSky!35}};
    }

    \draw[arr] (tools) -- (reg);
    \draw[arr] (reg) -- (parser);
    \draw[arr] (parser) -- (map)
        node[midway, above, lbl, align=center] {node\\[-1pt]registration}
        node[midway, below=1pt, llmb] {LLM};

    \pic at (14.3,0.3) {blk={oiBlue!70!black}{oiSky!35}};
    \node[sub, anchor=west, align=left] at (14.55,0.3) {block of a registered\\[-1pt]node (valid)};
    \pic at (14.3,-0.35) {blk={black!35}{black!8}};
    \node[sub, anchor=west, align=left] at (14.55,-0.35) {not registered\\[-1pt](invalid)};

    \node[data] (ctx) at (0,-3.3) {};
    \node[ttl] at ([yshift=-0.32cm]ctx.north) {Evidence context};
    \node[sub] at ([yshift=-0.2cm]ctx.center) {valid blocks of $\mathcal{B}$,\\[-1pt]full source,\\[-1pt]planned order};

    \node[key] (tag) at (3.75,-3.3) {};
    \node[ttl] at ([yshift=-0.32cm]tag.north) {EVIDENCE tagging};
    \node[sub] at ([yshift=-0.2cm]tag.center) {select and scope\\[-1pt]code already shown;\\[-1pt]assign priority};
    \node[llmb, anchor=center] at ([xshift=-0.3cm]tag.north east) {LLM};

    \node[data] (ext) at (7.5,-3.3) {};
    \node[ttl] at ([yshift=-0.32cm]ext.north) {Extracted evidence};
    \node[sub] at ([yshift=-0.2cm]ext.center) {tagged spans\\[-1pt]with priorities};

    \node[key] (anchor) at (11.25,-3.3) {};
    \node[ttl] at ([yshift=-0.32cm]anchor.north) {File/line anchor};
    \node[sub] at ([yshift=-0.2cm]anchor.center) {\texttt{anchorEvidence}\\[-1pt]resolves exact\\[-1pt]line numbers};
    \node[sysb, anchor=center] at ([xshift=-0.3cm]anchor.north east) {SYS};

    \node[proc, text width=2.75cm] (summary) at (15.45,-3.3) {};
    \node[ttl, align=center] at ([yshift=-0.5cm]summary.north) {Evidence-anchored\\[-1pt]summary};
    \node[sub, align=left] at ([yshift=-0.38cm]summary.center)
        {\textcolor{oiOrange!75!black}{\textbf{UNFOLD}}: full code\\[-1pt]\textbf{FOLD}: brief reference};

    \draw[arr] (ctx) -- (tag);
    \draw[keyarr] (tag) -- (ext);
    \draw[keyarr] (ext) -- (anchor);
    \draw[keyarr] (anchor) -- (summary)
        node[midway, above, lbl, align=center] {by priority,\\[-1pt]within\\[-1pt]budget};

    \draw[arr] (map.south) -- ++(0,-0.75) coordinate (turn) -| (ctx.north)
        node[pos=0.25, fill=white, lbl, inner sep=2pt]
            {after exploration completes: all valid blocks of $\mathcal{B}$};
    \node[draw=oiOrange!70!black, dashed, rounded corners=2pt, fill=oiOrange!4,
          inner sep=4pt, anchor=north] (tagex) at ([yshift=-0.5cm]tag.south)
        {\fontsize{6.4}{7.6}\selectfont\renewcommand{\arraystretch}{0.95}\begin{tabular}{@{}l@{\hspace{10pt}}l@{}}
         \multicolumn{2}{@{}l}{\scriptsize\sffamily\bfseries\color{oiOrange!70!black}EVIDENCE tag example}\\[1pt]
         \fontsize{6.4}{7.6}\selectfont\ttfamily\color{black!78}{<}{<}{<}EVIDENCE file="src/ansi.go"
           & \scriptsize\sffamily\color{black!65}priority annotation\\
         \fontsize{6.4}{7.6}\selectfont\ttfamily\color{black!78}\hspace{1.2em}scope="Render"{>}{>}{>}
           & \scriptsize\sffamily\color{black!65}{\setlength{\fboxsep}{1pt}\fcolorbox{oiOrange!75!black}{oiOrange!15}{\ttfamily UNFOLD-1}\,..\,\fcolorbox{oiOrange!75!black}{oiOrange!15}{\ttfamily UNFOLD-4}}\ core\\
         \fontsize{6.4}{7.6}\selectfont\ttfamily\color{black!78}\hspace{0.6em}...\ anchored code lines\ ...
           & \scriptsize\sffamily\color{black!65}{\setlength{\fboxsep}{1pt}\fcolorbox{black!40}{black!5}{\ttfamily FOLD}}\ supporting\\
         \fontsize{6.4}{7.6}\selectfont\ttfamily\color{black!78}{<}{<}{<}END\_EVIDENCE{>}{>}{>} & \\
         \end{tabular}};
    \draw[dashedge] (tagex.north -| tag.south) -- (tag.south);

    \node[cylinder, shape border rotate=90, aspect=0.22, draw=black!55, fill=black!5,
          line width=0.6pt, minimum width=1.9cm, minimum height=0.95cm,
          font=\footnotesize\sffamily\bfseries, text=black!80, anchor=north] (repo)
        at ([yshift=-0.65cm]anchor.south) {Repository};
    \draw[keyarr] (repo.north) -- (anchor.south)
        node[pos=0.45, right=2pt, lbl, text=oiOrange!70!black] {repo check};

    \node[llmb, anchor=west] (lg1) at (14.15,-4.7) {LLM};
    \node[sub, anchor=west, align=left] at ([xshift=2pt]lg1.east) {judges code it\\[-1pt]has been shown};
    \node[sysb, anchor=west] (lg2) at (14.15,-5.35) {SYS};
    \node[sub, anchor=west, align=left] at ([xshift=2pt]lg2.east) {deterministic; paths and\\[-1pt]lines from the repository};

    \begin{pgfonlayer}{background}
        \node[fill=oiSky!7, draw=oiBlue!25, line width=0.4pt, rounded corners=4pt,
              fit={(-1.6,1.4) (17.1,-0.95)}, inner sep=0pt] (lane1) {};
        \node[fill=oiOrange!6, draw=oiOrange!30, line width=0.4pt, rounded corners=4pt,
              fit={(-1.6,-2.0) (17.1,-4.25)}, inner sep=0pt] (lane2) {};
    \end{pgfonlayer}
    \node[lanetitle, anchor=north, text=oiBlue!70!black] at ([yshift=-4pt]lane1.north)
        {\textsc{Retrieval rounds}\ \ {\normalfont\scriptsize\sffamily\color{black!55}(Phase~1)}};
    \node[lanetitle, anchor=north, text=oiOrange!75!black] at ([yshift=-4pt]lane2.north)
        {\textsc{Annotation and summary}\ \ {\normalfont\scriptsize\sffamily\color{black!55}(Phases~2--3)}};
\end{tikzpicture}%
}
\caption{Evidence tagging and anchoring pipeline. During retrieval rounds, tool results are collected
into the effective blocks map $\mathcal{B}$ through node registration---any file the LLM reads and
registers is implicitly valid. In the annotation and summary phases, valid blocks are assigned priorities and converted
into EVIDENCE tags, extracted, and anchored to real file line numbers before producing an
evidence-anchored summary.}
\label{fig:annotation}
\end{figure*}

%% file: sections/eval_setup.tex
\section{Evaluation}
\label{sec:eval}

To understand both what \NAME{} can do and where it falls short, we evaluate it along four research questions.
\textbf{RQ1 (Effectiveness):} does \NAME{} raise the resolved rate of a repair agent on SWE-bench Verified and SWE-bench Pro?
\textbf{RQ2 (Ablation):} how much does each mechanism of \NAME{} contribute, and how does \NAME{} compare with agentic retrieval that keeps explicit state without a tree or delegates to an exploration sub-agent?
\textbf{RQ3 (Retrieval quality):} how precise and complete is \NAME's evidence, how does it vary with issue complexity, and does it reduce direction drift and premature termination?
\textbf{RQ4 (Cost):} what does \NAME{} cost, where does the cost come from, and how does it trade off against accuracy?

\subsection{Experimental Setup}
\label{sec:setup}

\textbf{Dataset.}
We evaluate on SWE-bench Verified~\cite{jimenez2024swebench, openai2024swebenchverified}, a benchmark of 500 real-world
GitHub issues spanning multiple projects (django, sympy, matplotlib, sphinx-doc, scikit-learn, etc.)
with ground-truth patches and developer-written test cases. Each issue requires the agent to understand
a bug report, locate the relevant code, and produce a patch that passes all associated tests.
To test retrieval on larger, multi-file changes in other languages, we add a subset of 300 of the 731 public SWE-bench Pro issues~\cite{swebenchpro}, drawn in proportion to each repository's share (11 repositories; Go, Python, JavaScript and TypeScript) and fixed before any experiment in this paper; it matches the full set in language mix and patch size (15.0\% vs.\ 14.4\% single-file changes, median 4 changed files). Ablations run on S150, a random sample of 150 Verified instances stratified by repository and by the benchmark's difficulty annotation, drawn with a fixed seed from metadata only; on S150, C0 and C1 resolve 73.3\% and 78.0\% (full benchmark: 73.9\% and 76.8\%). Instance lists are released with the artifact.

\textbf{Metrics.}
We evaluate at two levels. \emph{Retrieval quality} is measured against the locations changed by the ground-truth patch: file-level recall, precision and F1 of the files in the delivered evidence, and line-level recall of the changed lines; these are computed for C1 and the two localization baselines. \emph{End-to-end effectiveness} is measured by the \emph{resolved rate}, the percentage of issues whose generated patch passes all relevant test cases. We report resolved rate over 499 of the 500 Verified instances (sympy-20590 is excluded because the upstream branch it depends on has been deleted, so its evaluation environment can no longer be built) and over all 300 Pro instances. Every empty patch, error or timeout is counted as a failure, and no instance is re-run selectively.
We additionally report the \emph{empty-patch rate} as a separate diagnostic, since
empty patches indicate a failure to even attempt a fix rather than an incorrect fix.
C0 and C1 are additionally run three times on S150, for which we report pass@3 and pass$^{\wedge}$3.

\textbf{LLM backend.}
All configurations use GLM-5.1 \cite{glm5} as the sole LLM, for both the repair agent and the retrieval agent, with the same agent build and identical round and time limits (Table~\ref{tab:params}). In every run, future commits are removed and package and project-site downloads and web tools are blocked. Every LLM call, from the repair agent and from \NAME, uses the same model settings.

\textbf{Exploration protocol.} Because SWE-bench repositories are popular open-source projects, the repair agent in every configuration is instructed to treat the repository as unfamiliar, and a tool-call gate rejects searches, reads, edits and shell commands whose paths or identifiers do not appear in the issue text or an earlier tool output. This keeps each configuration's result a reflection of its own exploration rather than of recalled or fetched content.

\textbf{Ablation configurations.}
We define the following configurations to isolate the contribution of each \NAME{} component; each ablation changes exactly one switch relative to C1:

\begin{itemize}
    \item \textbf{C0 (NoRA):} No retrieval augmentation. The main agent explores the repository freely with its own tools, without the retrieval agent or any exploration sub-agent, and generates patches directly.
    \item \textbf{C1 (\NAME):} Full \NAME{} with tree-structured exploration, ordered parallel edge
          dispatch, evidence annotation and summarization, edge management, protocol compliance enforcement and graceful degradation.
    \item \textbf{C2 (NoTree):} \NAME{} without tree-structured exploration. The retrieval agent uses a
          flat strategy without the frontier queue, edge categories, or tree convergence; it still runs multiple rounds and annotates the files it selects, so it is a flat-retrieval condition rather than a naive one.
    \item \textbf{C3 (NoOrderedDispatch):} C1 without ordered parallel edge dispatch.
    \item \textbf{C4 (NoAnnotation):} C1 with retrieved blocks passed to the summary without evidence annotation.
    \item \textbf{C5 (NoSummary):} C1 without the final summary: the repair agent receives the retrieval-tree narrative and the annotated evidence with its fix hints (one-line notes on why a block matters for the fix).
    \item \textbf{C6 (NoEdgeMgmt):} C1 without edge management (Section~\ref{sec:robustness}): edges are never failed or retired, and stalled nodes are not retried.
    \item \textbf{C7 (NoCompliance):} C1 without protocol compliance enforcement: annotation and summary outputs are accepted as first produced, without checks or retries.
    \item \textbf{C8 (NoDegradation):} C1 without graceful degradation: when annotation or summarization fails, \NAME{} returns no evidence for that part instead of falling back to coarser evidence.
    \item \textbf{FlatFrontier:} an agentic baseline with persistent task state and a frontier queue but no tree: the retrieval agent keeps a flat FIFO list of pending exploration tasks.
    \item \textbf{Explore:} the repair agent delegates retrieval to a retrieval sub-agent that we adapt from the built-in Explore sub-agent of Claude Code~\cite{claudecode}, whose form is the closest to a retrieval sub-agent and which is used frequently in a commercial coding agent. We add the same retrieval requirements that \NAME's prompt states (read the code at every location that may need to change before reporting, and the same protocol for an unfamiliar repository) and port it into the same code base as \NAME: \NAME's read-only tool set, untruncated reports, the same LLM, and C1's repair-agent guidance with \NAME{} replaced by this sub-agent, under the same provenance gate.
\end{itemize}

\noindent Unlike the original submission, each of C3--C8 removes exactly one mechanism of Section~\ref{sec:approach} and keeps all others; C2 removes the tree together with the frontier and edge categories that depend on it. To compare scheduling policies, we further replace C1's FIFO frontier order with depth-first, relevance-ordered and LLM-selected order under the same per-round dispatch cap $K$.

\noindent \textbf{\NAME{} variants.} C1 comes in two configurations that differ only in the repair agent's retrieval guidance. The \emph{full} C1, used for the ablation, prompts the repair agent that it may re-invoke \NAME{} to check its edits after a fix (a post-edit completeness re-check). \emph{C1 lean} omits this prompt, so the repair agent calls \NAME{} less often---on demand and rarely again after an edit. On S150 the extra checking of the full version does not raise the resolved rate over C1 lean (Table~\ref{tab:ablation}), while C1 lean costs fewer tokens and less time, so we adopt C1 lean as the default: the main results on both benchmarks (Table~\ref{tab:main}), retrieval quality (Tables~\ref{tab:retrieval},~\ref{tab:complexity}) and pass@3/pass$^{\wedge}$3 are all reported under it. The full version, which backs the ablation, cost and drift analyses, additionally tightens evidence completeness through its post-edit re-check (Table~\ref{tab:drift}). The two configurations share the same retrieval agent, so their retrieval quality is identical.

\textbf{Evaluation mode.}
In the end-to-end test, the system operates in autonomous mode, where the main agent decides
whether to invoke the retrieval agent; \NAME{} is triggered on 307 of 499 cases. Retrieval quality (Section~\ref{sec:rq3}) is measured on a separate C1 run in a suggestion mode that recommends, but does not force, calling \NAME.

\textbf{Baselines.}
We compare against two recent localization methods:
\begin{itemize}
    \item \textbf{Agentless~\cite{xia2024agentless}:} Three-layer localization without agent
          exploration.
    \item \textbf{LocAgent~\cite{chen2025locagent}:} Multi-hop localization via dependency graph
          traversal.
\end{itemize}
Both use the same GLM-5.1 backend to isolate the effect of retrieval strategy from model capability.

\begin{table}[t]
\centering
\caption{Parameters and time budgets of \NAME.}
\label{tab:params}
\footnotesize
\begin{tabular}{@{}p{0.42\columnwidth} p{0.51\columnwidth}@{}}
\toprule
Parameter & Value \\
\midrule
round budget (default / max) & 10 / 30 \\
per-round dispatch cap $K$ (parallel mode) & 4 \\
lateral budget / global active-edge cap & 5 / 12 \\
failed-edge retirement & 2 dispatch cycles without new evidence \\
stalled-edge retirement & 3 rounds without progress \\
protocol retries per output & 2 \\
summary rounds & 7 \\
evidence budget & 48,000 chars \\
tree size & no cap on LLM-registered nodes; system fallback nodes capped at 8; bounded by the quotas above and by round and time budgets \\
retrieval-agent timeout & no global limit; 300\,s per phase, 180\,s for the final summary \\
\bottomrule
\end{tabular}
\end{table}

%% file: sections/eval_rq1.tex
\subsection{RQ1: Overall Effectiveness}
\label{sec:rq1}

Table~\ref{tab:main} presents the main results on SWE-bench Verified and SWE-bench Pro.
Rate is resolved \%; $\Delta$ is the percentage-point gap vs.\ C0 (NoRA). All configurations run under the same GLM-5.1 backend and the same protocol; every failure counts, including empty patches and infrastructure errors. Localization-only tools (Agentless, LocAgent) are compared
separately in Table~\ref{tab:retrieval}.

\begin{table}[t]
\centering
\caption{End-to-end results on SWE-bench Verified (499 instances) and SWE-bench Pro (300). Pass@3 and pass$^{\wedge}$3 are over three runs on S150.}
\label{tab:main}
\resizebox{\columnwidth}{!}{%
\begin{tabular}{llcccccc}
\toprule
& Configuration & Resolved & Empty & Rate & $\Delta$ & pass@3 & pass$^{\wedge}$3 \\
\midrule
\multirow{2}{*}{Verified}
& C0 (NoRA)    & 369 & 4 & 73.9 & --- & 81.3 & 67.3 \\
& C1 (\NAME) & \textbf{383} & \textbf{2} & \textbf{76.8} & +2.8 & \textbf{82.0} & \textbf{72.0} \\
\midrule
\multirow{2}{*}{Pro}
& C0 (NoRA)    & 147 & 2 & 49.0 & --- & -- & -- \\
& C1 (\NAME) & \textbf{155} & \textbf{0} & \textbf{51.7} & +2.7 & -- & -- \\
\bottomrule
\end{tabular}%
}
\end{table}

Retrieval augmentation improves the resolved rate from 73.9\% (C0) to 76.8\% (C1, our default \emph{C1 lean}), an increase of
2.8 percentage points (29 instances resolved only by C1 and 15 only by C0; McNemar exact $p=0.049$); C1 also produces fewer empty patches (2 vs.\ 4).

\textbf{Evidence behind the gain.}
C1's gain coincides with precise, line-anchored evidence: \NAME{} attains 0.732 localization precision (Table~\ref{tab:retrieval}) with
1.61 fix-target files on average, and its advantage over Agentless widens on multi-file bugs
(Table~\ref{tab:complexity}). Section~\ref{sec:quality} examines how often this evidence turns into a correct repair.

\textbf{Variability.} Across three runs on S150, C1 resolves 115--118 instances (mean 116.7) and C0 110--116 (mean 112.3); pass@3 is 82.0\% vs.\ 81.3\% and pass$^{\wedge}$3 is 72.0\% vs.\ 67.3\%.

\textbf{SWE-bench Pro.} C1 resolves 155 instances (51.7\%) and C0 147 (49.0\%).

%% file: sections/eval_rq2.tex
\subsection{RQ2: Component Ablation}
\label{sec:rq2}

We ablate each mechanism and report resolved rate on S150 (Table~\ref{tab:ablation}). All arms run in the same batch with the same build and the same round and time limits, and we verified from the run logs that each arm differs from C1 only in its switch. We anchor it on the full C1, whose ablated components lie in the shared retrieval agent, so the findings carry to the lean default. Because limits are matched but consumption is not, we report the actual calls and tokens next to each resolved rate. Paired over the instances where both C1 and the arm called \NAME{} before the first edit, the precision difference (C1 minus arm) has a bootstrap 95\% interval above zero only without the tree (C2, +0.078 [0.016, 0.139]) and without annotation (C4, +0.082 [0.016, 0.153]).

\begin{table}[t]
\centering
\caption{Component ablation, agentic baselines and scheduling policies on S150. $\Delta$ (percentage points) is relative to C1; the scheduling rows vary the dispatch order at the same per-round cap $K$ that C1's FIFO default uses; C1 lean is the lighter variant (leaner prompt, no post-edit re-check); calls and tokens are means per instance. Prec.\ is the file precision of the fix targets returned by the first retrieval call before the first edit, over the instances where that call returned evidence (a dash marks configurations without a retrieval-agent call). It differs from Table~\ref{tab:retrieval}, which uses C1 in suggestion mode on the 381 Verified instances.}
\label{tab:ablation}
\footnotesize
\setlength{\tabcolsep}{4pt}
\begin{tabular}{@{}lrrrrr@{}}
\toprule
Configuration & Resolved & $\Delta$ & Calls & Tokens & Prec. \\
\midrule
C0 (NoRA)              & 110 & $-$4.7 & 30.6 & 0.98M & -- \\
C1 (\NAME)           & 117 & ---        & 81.5 & 1.95M & 0.60 \\
C1 lean                & 118 & +0.7  & 55.8 & 1.57M & 0.68 \\
\midrule
C2 (NoTree)            & 113 & $-$2.7 & 51.6 & 1.90M & 0.53 \\
C3 (NoOrderedDispatch) & 114 & $-$2.0 & 105.2 & 2.51M & 0.54 \\
C4 (NoAnnotation)      & 114 & $-$2.0 & 99.8 & 1.93M & 0.52 \\
C5 (NoSummary)         & 116 & $-$0.7 & 85.4 & 2.04M & 0.55 \\
\midrule
C6 (NoEdgeMgmt)        & 115 & $-$1.3 & 92.3 & 2.25M & 0.64 \\
C7 (NoCompliance)      & 113 & $-$2.7 & 86.1 & 2.09M & 0.58 \\
C8 (NoDegradation)     & 111 & $-$4.0 & 86.3 & 2.15M & 0.61 \\
\midrule
FlatFrontier           & 114 & $-$2.0 & 56.6 & 1.73M & 0.54 \\
Explore                & 114 & $-$2.0 & 56.5 & 2.15M & -- \\
\midrule
DFS order              & 114 & $-$2.0 & 82.3 & 2.05M & 0.59 \\
Relevance order        & 117 & 0.0 & 88.5 & 2.05M & 0.59 \\
LLM-selected order     & 116 & $-$0.7 & 82.5 & 1.93M & 0.66 \\
\bottomrule
\end{tabular}
\end{table}

\textbf{Tree structure (C1 vs C2).}
Removing the tree structure (C2) lowers the resolved rate to 75.3\%, a 2.7pp drop from C1. In retrieval quality the difference lies in coverage rather than precision: C2 returns structured evidence on 46 S150 instances against C1's 71, with similar file precision over all delivered evidence files (0.46 vs.\ 0.45; this counts every delivered file on S150, not the fix-target precision of Table~\ref{tab:retrieval}) and line recall (0.77 in both). Qualitatively, the tree keeps queued directions in view instead of letting the agent return to the primary bug
location, which matters for multi-file fixes; Section~\ref{sec:discussion} discusses a two-file case that C1 resolves and C2 does not.

\textbf{Ordered parallel dispatch (C3).} Dispatching pending edges without the level-by-level order resolves 114 instances ($-$2.0pp); it makes 105.2 calls and spends 2.51M tokens per instance, against C1's 81.5 and 1.95M.

\textbf{Evidence annotation and summary (C4, C5).} Without annotation (C4), 114 instances are resolved ($-$2.0pp); its evidence package averages 55.7K characters on the instances that invoke \NAME, against C1's 63.5K, while C4 makes 99.8 calls per instance against C1's 81.5. Annotation thus changes the package and the calls only modestly at this scale. Without the final summary (C5), 116 instances are resolved ($-$0.7pp); the repair agent receives 58.5K characters of evidence per \NAME-invoked instance instead of 63.4K, and its input is 1.53M tokens against 1.56M.

\textbf{Robustness mechanisms (C6--C8).} Without edge management (C6), 115 instances are resolved ($-$1.3pp); unreported edges are continued more often (8.3 vs.\ 5.8 times per instance) and \NAME{} makes 92.3 calls against 81.5. Without compliance enforcement (C7), 113 are resolved ($-$2.7pp); no output is retried, and the cost is 86.1 calls and 2.09M tokens. Without graceful degradation (C8), 111 are resolved ($-$4.0pp); the evidence shrinks to 53.5K characters per \NAME-invoked instance against 63.4K, more retrieval results are flagged low-confidence (8 vs.\ 5), and the repair agent reads more (1.90M vs.\ 1.56M input tokens).

\textbf{Explicit state without a tree.} FlatFrontier keeps a persistent frontier of exploration tasks but no tree, so C1 vs.\ FlatFrontier isolates the tree and FlatFrontier vs.\ C2 isolates explicit task state: FlatFrontier resolves 114 instances, 2.0pp below C1 and 0.7pp above C2. Replacing the retrieval agent with the Explore retrieval sub-agent resolves 114 instances ($-$2.0pp) at 56.5 calls and 2.15M tokens per instance, against C1's 81.5 and 1.95M.

\textbf{Scheduling policy.}\label{sec:sched} C1 dispatches the frontier in FIFO order at the per-round cap $K=4$; replacing FIFO with DFS, relevance-ordered and LLM-selected dispatch at the same $K$ resolves 114, 117 and 116 instances. The dispatch order has at most a secondary effect; the gains come from the tree-structured retrieval state that all orders share.

%% file: sections/eval_rq3.tex
\subsection{RQ3: Retrieval Quality}
\label{sec:rq3}
\label{sec:quality}

Beyond end-to-end resolved rate, we evaluate the quality of \NAME's code localization by comparing
retrieved evidence against ground-truth patches (files and changed lines parsed from the golden
diff). All baselines (Agentless, LocAgent) are re-run under the same GLM-5.1 backend on
SWE-bench Verified (500) for a fair comparison. In the autonomous mode of Table~\ref{tab:main}, whether the repair agent calls \NAME{} varies from run to run (307 of 499 instances in the main run), which leaves few instances with a retrieval call to compare. To measure retrieval precision on more instances, we run C1 once more on Verified in a suggestion mode, in which the repair agent's instructions recommend calling \NAME{} but leave the decision to it; \NAME{} is called on 447 of 497 instances. All \NAME{} numbers in Tables~\ref{tab:retrieval} and~\ref{tab:complexity} come from this run and are computed with the same metric code as the baselines; the remaining analyses in this section use the main run. The two C1 configurations share the same retrieval agent, so these retrieval-quality numbers hold for both; we report them under C1 lean, our default configuration.

We distinguish two evidence sets for \NAME: its \emph{full evidence} (all retrieved files, used for
recall, aligned with the baselines' full candidate lists) and its \emph{fix targets} (the non-test source files that \NAME's summary lists as requiring modification, used for precision). \NAME{} is a retrieval-for-repair component: it aims to provide
sufficient and precise evidence for repair rather than to maximize recall.
Recall/Hit in Table~\ref{tab:retrieval} are computed over each method's full returned files;
Precision, F1, and \#F use each method's predicted set (fix targets for \NAME, all candidates for
baselines; test files are excluded from both). Elem Rec denotes function/class-level recall. Acc@3 (GT $\subseteq$ top-3 files) is reported on the same cases; \NAME's ranking lists its fix targets first and then its other evidence files in the order they appear. \NAME's metrics use the retrieval calls the main agent made with a fix intent before its first edit, on the 381 instances where such a call returned evidence; baselines are restricted to the same instances for fairness.

\begin{table}[t]
\centering
\caption{Retrieval quality on SWE-bench Verified, all under GLM-5.1, on the 381 instances where the main agent called \NAME{} with a fix intent before editing (suggestion mode); \NAME{} is the C1 lean configuration.}
\label{tab:retrieval}
\resizebox{\columnwidth}{!}{%
\begin{tabular}{lcccccccc}
\toprule
Config & Hit & Recall & Precision & F1 & Acc@3 & Elem Rec & Line Rec & \#F \\
\midrule
Agentless & 0.880 & 0.817 & 0.645 & 0.696 & 0.809 & 0.607 & N/A & 1.97 \\
LocAgent  & \textbf{0.992} & \textbf{0.950} & 0.454 & 0.583 & \textbf{0.934} & \textbf{0.864} & N/A & 2.95 \\
\midrule
\NAME & 0.882 & 0.806 & \textbf{0.732} & \textbf{0.770} & 0.861 & 0.758 & \textbf{0.681} & \textbf{1.61} \\
\bottomrule
\end{tabular}%
}
\end{table}

\textbf{Precision (fix targets).}
\NAME{} achieves a localization precision of 0.732, compared with Agentless (0.645) and
LocAgent (0.454). LocAgent's higher recall comes at the cost of returning more candidate files
(2.95 on average vs.\ \NAME's 1.61 fix-target files), diluting precision.

\textbf{Recall / hit rate (full evidence).}
\NAME's hit rate (0.882, fraction of issues where at least one GT file is retrieved) compares with Agentless
(0.880) and LocAgent (0.992); full recall (all GT files retrieved) is 0.806, against
Agentless (0.817) and LocAgent (0.950).

\textbf{Line-level localization.}
\NAME{} anchors evidence to concrete line ranges, recalling 68.1\% of GT changed lines---an ability the
file-/function-level baselines do not provide (N/A).

\textbf{F1 (precision--recall balance).}
Computing per-instance F1 within each method's own predicted set, \NAME{} attains an F1 of 0.770,
against Agentless (0.696) and LocAgent (0.583). LocAgent's high recall is offset by low
precision, and \NAME{} has the highest F1 of the three.

\textbf{Localization accuracy (Acc@3).}
On the same instances (with
baselines restricted to them), \NAME{} reaches an Acc@3 of 0.861, against Agentless
(0.809) and LocAgent (0.934). For retrieval-for-repair, where the downstream agent acts
directly on the retrieved files, precise and compact evidence is more valuable than exhaustive
candidate coverage.

\textbf{Localization by bug complexity.}
Table~\ref{tab:complexity} stratifies precision and hit rate by the number of files modified in the
ground-truth patch and by the call-chain distance from the issue to the gold functions, on the same common subset used for Acc@3. \NAME's precision is 0.737, 0.684 and 0.731 on issues with one, two and three or more gold files (332, 35 and 14 instances), and 0.781 vs.\ 0.674 at call-chain distance 0--1 vs.\ $\ge$2. Agentless falls from 0.656 to 0.468 by file count and from 0.742 to 0.503 by distance. LocAgent keeps a hit rate of 0.975--1.000 by returning more files, at a precision of 0.432--0.577. Over the 1234 retrieval calls, the final trees reach a mean depth of 1.3 (maximum 10) and a mean breadth, the largest number of nodes at one depth, of 3.2 (maximum 19).

\begin{table}[t]
\centering
\caption{Precision / hit rate by ground-truth complexity, on the common subset; distance is the call-chain distance from the issue to the gold functions; \NAME{} is the C1 lean configuration.}
\label{tab:complexity}
\resizebox{\columnwidth}{!}{%
\begin{tabular}{llccccc}
\toprule
& & \multicolumn{3}{c}{Gold files} & \multicolumn{2}{c}{Distance} \\
Method & Metric & 1 & 2 & 3+ & 0--1 & $\ge$2 \\
\midrule
\multirow{2}{*}{Agentless} & Precision & 0.656 & 0.597 & 0.468 & 0.742 & 0.503 \\
                           & Hit       & 0.882 & 0.879 & 0.818 & 0.921 & 0.830 \\
\midrule
\multirow{2}{*}{LocAgent}  & Precision & 0.438 & 0.577 & 0.521 & 0.469 & 0.432 \\
                           & Hit       & \textbf{0.991} & \textbf{1.000} & \textbf{1.000} & \textbf{1.000} & \textbf{0.975} \\
\midrule
\multirow{2}{*}{\NAME}   & Precision & \textbf{0.737} & \textbf{0.684} & \textbf{0.731} & \textbf{0.781} & \textbf{0.674} \\
                           & Hit       & 0.873 & 0.971 & 0.857 & 0.927 & 0.841 \\
\bottomrule
\end{tabular}%
}
\end{table}

\textbf{From evidence to repair.} Of the 307 instances where \NAME{} was invoked, the tree reached all developer-modified files in 286, all of them entered the final evidence in 264, the repair agent edited all of them in 239, and 195 were resolved. Most losses therefore happen after retrieval: of the 264 instances whose evidence covered every developer-modified file, 69 were not resolved, 25 because the repair agent did not edit all of these files and 44 because its edit was wrong.

\textbf{Direction drift and premature termination.}\label{sec:drift} We measure both failures directly from the trajectories (Table~\ref{tab:drift}), using one extractor on the repair agent's trajectory for both configurations (C1 here is the full configuration, measured on the autonomous main run); for C1 a file counts as explored when \NAME's tree or evidence covered it, and abandoned hypotheses are the tree's failed or retired edges, which C0 does not record. C1 re-reads fewer files (6.3 vs.\ 8.0 per instance), repeats fewer identical tool calls (0.56 vs.\ 0.88), leaves fewer gold files seen but unexplored (0.012 vs.\ 0.022) and stops with incomplete evidence less often (5.4\% vs.\ 6.8\% of instances). The per-instance differences correlate only weakly with the resolved difference ($|r|\le0.12$), so lower drift alone does not explain which instances C1 gains.

\begin{table}[t]
\centering
\caption{Drift and premature-termination indicators for the full C1 on Verified (mean per instance), and the Pearson correlation between the per-instance indicator difference (C1 minus C0) and the per-instance resolved difference; for abandoned hypotheses the correlation uses C1's value.}
\label{tab:drift}
\footnotesize
\setlength{\tabcolsep}{4pt}
\begin{tabular}{@{}lrrr@{}}
\toprule
Indicator & C0 & C1 & corr. \\
\midrule
repeated file visits           & 8.00 & 6.27 & 0.12 \\
redundant tool calls           & 0.88 & 0.56 & $-$0.07 \\
abandoned hypotheses           & -- & 0.59 & $-$0.08 \\
unexplored relevant paths      & 0.022 & 0.012 & $-$0.11 \\
stop with incomplete evidence  & 0.068 & 0.054 & $-$0.12 \\
\bottomrule
\end{tabular}
\end{table}

%% file: sections/eval_rq4.tex
\subsection{RQ4: Cost Analysis}
\label{sec:rq4}

The cost here is for the full C1 (the complete configuration, with the post-edit re-check); C1 lean, our default, costs less (quantified at the end of this section). Table~\ref{tab:cost} reports per-instance calls, tokens and time over all 499 Verified instances. Each LLM call of C1 is attributed to its source from the run logs: the repair agent, including the evidence package it carries once retrieval returns; \NAME's retrieval rounds and edges, whose input we split into the fixed protocol prompt that every edge call re-sends (estimated as an upper bound) and the retrieval content; evidence annotation and summarization; and recovery calls that redo annotation when a key file received no evidence. Prompts are rebuilt from persistent state rather than accumulated history, so the per-edge context is bounded in the parallel phase; in the serial phase it grows with the tree.

\begin{table}[t]
\centering
\caption{Cost on SWE-bench Verified (499 instances; mean per instance). Input includes cached input. Indented rows split the full C1 by source and sum to its total; the retrieval-content and protocol-prompt rows split the input of the same retrieval calls. Time is wall-clock for C0 and C1 and model time for the sources. For Agentless and LocAgent, the total tokens of their localization stage are listed under Input. The C1 rows are the full configuration; C1 lean, the default, costs less (deep-lean row, measured on S150).}
\label{tab:cost}
\footnotesize
\setlength{\tabcolsep}{3pt}
\begin{tabular}{@{}lrrrr@{}}
\toprule
Config / source & Calls & Input & Output & Time (s) \\
\midrule
C0 (NoRA)                        & 32.7 & 1.08M & 7.4K & 275 \\
C1 (full)                        & 85.5 & 2.08M & 55.8K & 1117 \\
\quad repair agent               & 26.4 & 1.18M & 8.1K & 271 \\
\quad\quad of which carried evidence & --    & 0.38M & --         & -- \\
\quad \NAME{} retrieval content ($\ge$) & 48.7 & 0.27M & 28.9K & 870 \\
\quad \NAME{} protocol prompt ($\le$) & --       & 0.48M & --         & -- \\
\quad annotation + summary       & 10.4 & 0.15M & 18.8K & 490 \\
\quad recovery                   & 0.04 & 0.6K & 0.0K & 1 \\
\midrule
Deep lean (S150)                 & 50.0 & 1.32M & 26.8K & 667 \\
Agentless (retrieval)            & 4.5 & 16.5K & -- & -- \\
LocAgent (retrieval)             & 31.0 & 807K & -- & -- \\
\bottomrule
\end{tabular}
\end{table}

C1 uses 1.9$\times$ the input tokens, 7.6$\times$ the output tokens and 4.1$\times$ the time of C0. The output overhead is the protocol's structured emissions---per-round tree updates, evidence tags and fix rationale---which a general LLM not specialized for the format produces verbosely, and which fine-tuning for the mechanism could shorten (Section~\ref{sec:conclusion}). Of the 1.00M extra input tokens per instance, at most 0.48M (48\%) is the protocol prompt that keeps the LLM in the tree-update working mode; it does not grow with exploration and can be reduced by a leaner protocol or prefix caching. The retrieval content takes at least 0.27M; the repair agent uses 0.10M more than C0, making fewer calls (26.4 vs.\ 32.7) with the evidence package in its context; annotation and summary take 0.15M. The added exploration widens the scope to related code: both configurations have read about 91\% of the gold edit locations before their first edit, and C1 has in addition read 1.9 non-gold source files per \NAME-invoked instance against C0's 1.1, which lowers the risk of missing related locations.

\textbf{Cost follows difficulty.} In autonomous mode the repair agent calls \NAME{} only when it needs to. Grouping instances by the tokens C0 itself spends, \NAME{} is invoked on 36\% of the cheapest third and 86\% of the most expensive third. C1 spends 0.60M input tokens per instance on the cheapest third against C0's 0.20M, and 4.23M against 2.53M on the most expensive third, so the ratio falls from 3.0$\times$ to 1.7$\times$ as the task gets harder. In suggestion mode, where the repair agent is told to use \NAME{} and invokes it on 447 of 497 instances (Section~\ref{sec:rq3}), an instance costs 72.2 calls and 1.75M input tokens, against 85.5 and 2.08M in autonomous mode: \NAME{} is invoked on more instances but is rarely called again after the first edit (13 post-edit calls against 236).

\textbf{What the added work does.} A passing test does not show that a repair was made carefully, so we also compare how C0 and C1 reach their patches on the instances where \NAME{} was invoked. With \NAME, 96.4\% of edits were preceded by reading the code they replace (C0: 94.5\%); on the 176 instances where other source files reference the changed functions, the trajectory examined 24\% of those files (C0: 21\%); and the repair agent made fewer calls (32.8 vs.\ 40.9) and, with the evidence package in its context, used 1.69M input tokens against C0's 1.49M. The post-edit completeness check ran on 235 instances; it never led the repair agent to edit a further gold file, and in 9 instances it was followed by an edit to a non-gold source file, so in these runs it confirmed patches rather than extended them.

\textbf{Cost--accuracy.} A further \emph{deep lean} setting starts from C1 lean, stops each retrieval once the fix location and its implementation have been read, and has the summary narrate the tree and give each fix hint once, with line numbers. On S150 it resolves 115 instances against C1 lean's 117.5 (mean of two runs) at 84\% of C1 lean's tokens and 85\% of its time (Table~\ref{tab:cost}). Matching budgets on tokens, C0 reaches a comparable resolved rate only with far more computation: continued past its normal stop, C0 needs about 4.0$\times$ C1 lean's input tokens per instance to resolve 119 instances, against C1 lean's 117.5, because C1 lean front-loads retrieval before editing while C0 accumulates context linearly within a single session.

\textbf{Summary.} The full C1's extra cost is fully accounted for over 499 instances (Table~\ref{tab:cost}): up to half is the fixed protocol prompt, the rest retrieval. Our default C1 lean is cheaper still---about 1.6$\times$ C0's input tokens on S150, against full C1's 2.0$\times$ (Table~\ref{tab:ablation}).

%% file: sections/discussion.tex
\subsection{Discussion}
\label{sec:discussion}

\textbf{When does \NAME{} help most?}\label{sec:cases}
On Verified, \NAME{} helps most on sympy (+6 of 74 instances), astropy (+3 of 22) and django (+3 of 231), and gives no gain on matplotlib. In django\_\_django-10554 (ordering a union queryset), whose fix touches \texttt{sql/query.py} and \texttt{sql/compiler.py}, the tree's edges from \texttt{QuerySet.union} reached \texttt{Query.clone} and \texttt{clear\_ordering} in the first file and \texttt{SQLCompiler.get\_order\_by} and \texttt{get\_combinator\_sql} in the second; C1 corrected the ordering in the compiler and passed, while C2 and FlatFrontier both edited only \texttt{sql/query.py} and failed. Conversely, on documentation-focused projects (e.g.,
sphinx-doc), \NAME{} provides less benefit, as the code-oriented retrieval strategy is less effective
for issues rooted in prose documentation. \NAME{} can also mislead. In matplotlib\_\_matplotlib-25332 its evidence centred on \texttt{figure.py} and missed \texttt{cbook.py}, where the fix belongs, so C1 failed where C0 passed; in django\_\_django-15973 the evidence listed 19 files without the migration autodetector, and C1 spread its patch over 8 files while C0 changed only the autodetector.

\textbf{Precision--recall trade-off in retrieval.}
Retrieval methods trade precision for recall differently. LocAgent maximizes
recall (0.992 hit rate) by returning more candidate files (2.95 on average) at low precision (0.454). \NAME{} instead optimizes for precise, repair-ready evidence: 1.61 files to modify per instance, precision 0.732, F1 0.770.

\textbf{Failure analysis.} Classifying every failure by pipeline stage, wrong edits to the right files are the largest group for both configurations: 44 of C1's 116 failures and 83 of C0's 130. Of the rest of C1's failures, 35 never invoked \NAME, retrieval missed a gold file in 11, a retrieved gold file was dropped from the evidence in 11, a gold file in the evidence was not edited in 11, and 4 runs failed; of C0's, 41 did not edit every gold file and 6 runs failed. The main remaining limit is the repair step, not retrieval.

\textbf{What convergence and anchoring guarantee.}\label{sec:guarantees} Convergence guarantees that every explicitly instantiated direction is reported, failed or retired before summarization, not that the repository is covered exhaustively; at the round cap the summary lists the edges left unexplored. Anchoring matches each delivered block against the file content, so its path and start line exist in the repository; where the match is partial or ambiguous the range is estimated or the first occurrence is taken and marked as less certain. It does not ensure that the anchored lines are the locations that need to change.

\subsection{Threats to Validity}
\label{sec:threats}

\textbf{Internal validity.}
Our evaluation uses a single LLM backend (GLM-5.1), which may limit generalizability to other
models. As a simple cross-backend check, we also ran C0 and C1 on S150 with a newer model, DeepSeek-V4.1-Flash, and saw the same direction, with retrieval helping on a number of cases; a controlled multi-model study is left to future work. We report variance over three runs of the main configurations; ablations run once on S150 because of compute limits, and every failure, including infrastructure errors, is counted. Round and time limits are matched across configurations but token consumption is not, so we report it next to every result.

\textbf{External validity.}
SWE-bench Verified covers real GitHub issues but not all bug types, and it is mostly Python; the SWE-bench Pro subset adds Go, JavaScript and TypeScript and larger multi-file changes, but not all regimes.

\textbf{Construct validity.}
Resolved rate depends on the SWE-bench harness and its tests, some of which may be flaky or weak. We use the
standardized harness without modification and report process measures of the trajectories that do not depend on the tests (Section~\ref{sec:rq4}). Data leakage is mitigated by removing future commits and blocking package downloads, project sites and web tools in every run.

%% file: sections/availability.tex
\section{Data Availability}
\label{sec:availability}

Our replication package (\url{https://anonymous.4open.science/r/treera-artifact-F870}) contains, for every configuration, the per-instance retrieval outputs, evidence summaries, localization lists and patches, plus the evaluation and analysis scripts, the full prompts of the repair agent and of \NAME{} (with product names removed), the retrieval protocol specification and the parameters. The retrieval component is part of a deployed commercial product, so its source code cannot be released.

%% file: sections/conclusion.tex
\section{Conclusion}
\label{sec:conclusion}

We presented \NAME, a retrieval agent that keeps exploration state explicit and persistent through a search tree, a frontier scheduler and edge lifecycle management. On SWE-bench Verified it raises the resolved rate of the same repair agent from 73.9\% to 76.8\% and names the files to modify with higher precision than Agentless and LocAgent; on SWE-bench Pro the gain is 2.7 points, and our default C1 lean adds about 1.6$\times$ the agent's input tokens.

\textbf{Future work.} Building \NAME\ showed that a mechanism suited to the task can still be costly to run on a general-purpose LLM, because following its protocol carries a large overhead: up to half of the extra input tokens is the protocol prompt (Section~\ref{sec:rq4}), and dropping the compliance checks lowers the resolved rate (Section~\ref{sec:rq2}). A leaner protocol or prompt caching can reduce the prompt cost, but not the effort of keeping the model in protocol; fine-tuning the model for the mechanism could reduce both. Because the mechanism produces structured, verifiable traces, we see a recursive self-improvement loop---fine-tuning the model on its own trajectories to follow the retrieval protocol natively---as a promising direction.

%% file: sections/bib.tex
\bibliographystyle{IEEEtran}